\documentclass[runningheads]{llncs}
\usepackage[T1]{fontenc}
\usepackage{amsmath,amssymb,booktabs,tabularx,array,longtable}
\usepackage{xcolor,tikz,enumitem,listings,graphicx}
\usepackage[breakable]{tcolorbox}
\usepackage{xspace,accsupp}
\usetikzlibrary{arrows.meta,positioning,fit,backgrounds}
\usepackage[colorlinks=true,allcolors=blue,bookmarksopen,bookmarksnumbered]{hyperref}
\usepackage{orcidlink}
\usepackage{xurl}
\newcommand{\doi}[1]{\url{https://doi.org/#1}}
\usepackage[nameinlink]{cleveref}
\crefname{section}{Sec.}{Secs.}
\Crefname{section}{Sec.}{Secs.}
\crefname{subsection}{Sec.}{Secs.}
\Crefname{subsection}{Sec.}{Secs.}
\crefname{figure}{Fig.}{Figs.}
\Crefname{figure}{Fig.}{Figs.}
\crefname{table}{Tab.}{Tabs.}
\Crefname{table}{Tab.}{Tabs.}
\crefname{equation}{Eq.}{Eqs.}
\Crefname{equation}{Eq.}{Eqs.}
\crefname{appendix}{App.}{Apps.}
\Crefname{appendix}{App.}{Apps.}
\newcounter{codeline}

\crefname{codeline}{line}{lines}
\Crefname{codeline}{Line}{Lines}
\newcommand{\codelinelabel}[1]{\refstepcounter{codeline}\label{#1}}
\newcommand{\tool}{ALIEN}
\newcommand{\ufosourcecitation}{\cite{ufo2022}}
\DeclareRobustCommand{\AlienTitle}{\texorpdfstring{\BeginAccSupp{method=pdfstringdef,ActualText=ALIEN}$\pmb{\forall}$\textbf{LI}$\pmb{\exists}$\textbf{N}\EndAccSupp{}}{ALIEN}\xspace}
\DeclareRobustCommand{\LeanTitle}{\texorpdfstring{\BeginAccSupp{method=pdfstringdef,ActualText=Lean}\textbf{L}$\pmb{\exists}\pmb{\forall}$\textbf{N}\EndAccSupp{}}{Lean}\xspace}
\hypersetup{pdftitle={ALIEN: an Automatic Lean Verification Framework for UFO Ontological Models}}
\newcommand{\code}[1]{\texttt{#1}}
\newcommand{\leansourceglyph}[1]{\raisebox{0pt}[1.1ex][0pt]{\resizebox{!}{1.1ex}{#1}}}
\newcommand{\leansourceicon}{\texorpdfstring{\textcolor{blue}{\leansourceglyph{\textbf{L}}\leansourceglyph{$\pmb{\exists}$}\leansourceglyph{$\pmb{\forall}$}\leansourceglyph{\textbf{N}}}}{Lean source}}
\newcommand{\leanfile}[2]{#2\,\smash{\textsuperscript{\href{https://github.com/smnicoletti/lean-ufo/blob/alien-v1.0.0/#1}{\leansourceicon}}}}
\newcommand{\leandecl}[3]{\leanfile{#1\#L#3}{#2}}
\newcommand{\ufocat}[1]{\textnormal{\fontfamily{phv}\selectfont\textsc{#1}}}
\newcommand{\ufopred}[1]{\mathsf{#1}}
\newcommand{\cost}{\operatorname{cost}}

\newcommand{\ufo}{\mathcal{U}}
\newcolumntype{Y}{>{\raggedright\arraybackslash}X}
\definecolor{codered}{RGB}{140,0,35}
\definecolor{codeblue}{RGB}{35,80,145}
\definecolor{codegreen}{RGB}{35,115,65}
\definecolor{codepurple}{RGB}{95,55,145}
\definecolor{codegray}{RGB}{246,246,246}
\lstdefinelanguage{LeanFour}{
  morekeywords={import,namespace,end,section,variable,universe,structure,class,
    instance,extends,where,inductive,deriving,match,with,theorem,lemma,def,
    example,forall,exists,fun,by,if,then,else,let,in,ufo_model,worlds,things,given},
  morekeywords=[2]{Type,Prop,True,False,Unit,Nonempty,DecidableEq,Sort,Set,
    Option,List,Fin,Subtype,Bool,UFO,UFOAxioms4},
  morekeywords=[3]{intro,intros,exact,apply,refine,constructor,cases,case,have,
    show,unfold,simp,rfl,trivial,infer_instance,left,right,obtain,exists,subst,
    omega,derive_relations,certify,certify_fresh},
  morekeywords=[4]{ObjectKind,Object,Role,ObjectType,ModeKind,Mode,Phase,
    ModeType,InheresIn,Characterization,HasValue,Constitution,certified,sig},
  alsoletter={_'},sensitive=true,morecomment=[l]{--}}
\lstdefinestyle{leanblock}{language=LeanFour,
  basicstyle=\ttfamily\small,
  keywordstyle=\color{codered}\bfseries,
  keywordstyle=[2]\color{codeblue}\bfseries,
  keywordstyle=[3]\color{codegreen}\bfseries,
  keywordstyle=[4]\color{codepurple},
  commentstyle=\color{gray},stringstyle=\color{codered},
  columns=fullflexible,keepspaces=true,showstringspaces=false,
  frame=single,rulecolor=\color{black!20},backgroundcolor=\color{codegray},
  framerule=0.3pt,numbers=left,stepnumber=1,
  numberstyle=\ttfamily\scriptsize\color{black!70},numbersep=.3em,
  xleftmargin=2.2em,framexleftmargin=1.7em,xrightmargin=0.5em,
  literate={->}{{$\to$}}2 {=>}{{$\Rightarrow$}}2 {:=}{{$:=$}}2
    {::}{{$::$}}2}
\NewDocumentEnvironment{contributionbox}{}{%
  \begin{tcolorbox}[breakable,lines before break=4,
    colback=black!6,colframe=black!45,
    boxrule=.8pt,arc=.4mm,boxsep=0pt,
    left=1.3ex,right=1.3ex,top=1.3ex,bottom=1.3ex,
    before skip=1.3ex,after skip=1ex]%
  \linespread{1.05}\selectfont\textbf{Summary of contributions:}%
}{%
  \end{tcolorbox}%
}
\title{\AlienTitle: an Automatic \LeanTitle Verification Framework for UFO Ontological Models}
\titlerunning{ALIEN: Automatic Verification of UFO Models}
\author{Stefano M. Nicoletti\,\orcidlink{0000-0001-5522-4798}}
\authorrunning{S. M. Nicoletti}
\institute{Department of Pure and Applied Sciences, University of Urbino, Italy\and
Semantics, Cybersecurity \& Services, University of Twente, the Netherlands\\
\email{stefano.nicoletti@uniurb.it}}
\begin{document}
\raggedbottom
\setlength{\intextsep}{10pt plus 2pt minus 2pt}
\setlength{\textfloatsep}{12pt plus 2pt minus 2pt}
\setlength{\floatsep}{10pt plus 2pt minus 2pt}
\renewcommand{\thelstlisting}{\arabic{lstlisting}}
\renewcommand{\lstlistingname}{Code}
\crefname{listing}{Code}{Codes}
\Crefname{listing}{Code}{Codes}
\maketitle
\begin{abstract}
  Foundational ontologies provide concepts and constraints for describing a domain with respect to its real-world semantics. The Unified Foundational Ontology (UFO) is one such ontology, and -- through the years -- has informed modelling languages, domain ontologies and attracted interest at NASA's Jet Propulsion Laboratory and ISO. Yet checking a concrete UFO model can require reasoning across possible situations and following dependencies between entities, making even small models difficult to assess by inspection. To address this, we present \tool{}, a domain-specific language and automatic verification framework for finite UFO models based on Lean. With \tool{}, modellers declare entities, worlds, and facts, and the tool checks them against the encoded UFO axioms. Successful checks produce reusable Lean certificates, while failures yield counterexamples and explanations in the model's own vocabulary. The implementation combines a verified checker with checked reuse of earlier certificates. We also prove polynomial bounds on its algorithmic work for a stated unit-cost model, by attaching counts to executable definitions and composing their bounds. These bounds are complemented by experimental evaluation of \tool{} -- with a benchmark suite timing certification, diagnosis, and generated workloads -- and regression tests. \tool{} thus provides a way to make UFO's formal commitments actionable: modellers develop and extend models with reusable proofs of conformance, benefitting from diagnostics to guide revision.
\end{abstract}

\section{Introduction}\label{sec:intro}
Ontologies help shape the models we build: they supply a vocabulary for describing a domain w.r.t. real-world semantics, together with axioms governing how its concepts relate. Using that vocabulary commits a model to constraints on its entities, their properties, and the relationships between them. As ontologies become part of modelling languages and engineering methods, checking these commitments becomes a practical concern: does a particular model instance satisfy the theory on which it is based?

\noindent The Unified Foundational Ontology (UFO) provides such a foundational theory~\cite{ufo2022}. Its concepts include \ufocat{Objects}, properties, and \ufocat{Roles}, with distinctions intended to apply across domains: in this sense, UFO is a \emph{foundational} ontology. Among others, it grounds the OntoUML language and has informed analyses of UML, business-process languages, and enterprise architectures~\cite{ufo2022}. Applications include resources and capabilities in ArchiMate~\cite{azevedo2015resources}, service relationships~\cite{nardi2015services}, and the domain of value and risk~\cite{sales2018common}. Interest extends to systems engineering, with manifestations of interest from NASA's Jet Propulsion Laboratory ~\cite{twente2024nasa} and ISO: in fact, UFO is also the subject of ISO/IEC DIS 21838-5, a Draft International Standard under development in the series on top-level ontologies~\cite{iso2026ufo}. These applications and the standardization effort strengthen the case for tools that let modellers inspect the consequences of adopting UFO and check concrete models against its axiomatisation.

\paragraph{Problem statement.}
UFO's rules can concern several possible situations at once: its reference formalization uses quantified modal logic, where \emph{worlds} represent those situations. Consider a person, Mark, who is an employee. Classifying Employee as a UFO \ufocat{Role} requires that Mark can cease to be an employee in some alternative world, a property UFO calls \emph{anti-rigidity}. Checking a finite model instance therefore requires examining Mark's classification across its worlds, alongside the other entities and relations constrained by the axioms. We want a modeller to be able to declare this interpretation and automatically obtain a proof that it satisfies the encoded theory, or an explanation of what prevented certification. Existing approaches support bounded instance exploration through Alloy~\cite{braga2010}, knowledge-graph reasoning and validation through gUFO~\cite{gufo2026}, and textual ontology authoring through Tonto~\cite{tonto2024}. Our approach is orthogonal to these, as its task is to turn a supplied finite interpretation into reusable proof evidence, with diagnostics that help the modeller revise it (more details in \Cref{sec:related}).

\paragraph{Our approach.}
We present \tool{}, a domain-specific language (DSL) and automatic verification framework built in Lean, a modern interactive theorem prover which combines a programming language with proof assistant capabilities~\cite{lean4}. The formal specification that is the target of our automation framework comes from our companion mechanization of UFO's formalisation~\cite{applont}: it supplies the semantic definitions, theorem proofs, and justified corrections to the reference axiomatization. \tool{} makes this theory available through model declarations and automation: the modeller names worlds and entities, states their relationships, and requests certification. A compiler constructs the finite interpretation, and a checker evaluates its axiom obligations. Proved soundness results connect successful Boolean checks to the semantic axioms, allowing the tool to assemble a \emph{certificate}: a Lean theorem that the generated model satisfies the encoded axiom package. The modeller can then reuse that theorem without writing the individual axiom proofs. Failed certification produces reports identifying relevant entities and worlds, while openly distinguishing a model violation from limitations of witness search or proof construction. We also study how the implemented algorithms scale, proving polynomial bounds on counted operations for the fixed axiom registry. These bounds cover the stated algorithmic work, while Lean's proof-processing time remains outside their scope. The resulting workflow thus combines model authoring, automatic checking, and mechanised evidence in the same environment.

\begin{contributionbox}
  \begin{enumerate}[label=\textbf{\arabic*.},leftmargin=*,topsep=.3ex,partopsep=0pt,itemsep=.1ex,parsep=.1ex,beginpenalty=10000]
    \item A model language that automates finite UFO instances validation and produces reusable Lean certificates, with diagnostics for failed checks.
    \item Algorithms designed for efficient verification, combining direct table lookups during execution with a compact, provably equivalent representation for proof construction.
    \item Mechanized checker correctness and operational cost results, with explicit boundaries for the frontend, native evaluation, and proof processing.
    \item A reproducible evaluation of source-inspired models from \cite{ufo2022} and measured certification, diagnostic, and algorithmic runtimes, with regression tests for expected outcomes, certificate reuse, and diagnostic agreement.
  \end{enumerate}
\end{contributionbox}

\paragraph{Structure of the paper.}
\Cref{sec:foundation} introduces the UFO concepts and Lean formalization underlying \tool{}. \Cref{sec:use} follows a model from its declaration and certification to its extension. We then explain what a certificate establishes and the boundaries of the proofs in \Cref{sec:semantics}, before presenting the implementation, incl. checking algorithms and certificate reuse, in \Cref{sec:implementation}. \Cref{sec:diagnostics} explains how diagnostics help interpret failed checks, and \Cref{sec:cost} showcases the operational cost guarantees. \Cref{sec:evaluation} presents the evaluation with measured runtimes. Finally, \Cref{sec:related} compares \tool{} with the closest approaches, and \Cref{sec:conclusion} brings together conclusions, limitations, and future directions. \Cref{app:cost-details} derives the cost bounds, and \Cref{app:evaluation} gives experiment details, test coverage, and complete measurements.

\section{Formal Foundations and UFO Predicates}\label{sec:foundation}
The verifier infrastructure presented here needs a precise theory against which to check each model instance specified in the DSL. For this objective, we use the Lean theory developed in our companion work~\cite{applont}, archived separately~\cite{coreartifact}. It covers UFO's full axiomatic presentation of Guizzardi et al.~\cite{ufo2022}: Sections 3.1--3.13 and the Section 4 \ufocat{Type} structures, with explicit semantic choices and justified corrections. To foster understanding of DSL-encoded model instances, we present an example that follows UFO's predicates. A first useful distinction is between \ufocat{Individuals}, such as Mark, and \ufocat{Types}, such as Person and Employee. Mark \emph{instantiates} Person when he is a person in a given world. Employee \emph{specializes} Person when every employee is a person in every world. The classification of \ufocat{Types} also matters: a \ufocat{Kind}, such as Person, supplies a basic classification of its instances, whereas a \ufocat{Role}, such as Employee, can be acquired or lost. \ufocat{Kinds} are rigid, so their instances retain that classification across worlds. \ufocat{Roles} are anti-rigid in the sense introduced above. UFO also represents particular properties as entities. A flower's particular colour is a \ufocat{Quality}, distinct from its value, such as red, which other flowers may share. The \ufocat{Quality} \emph{inheres in} the flower, its \emph{bearer}. UFO groups \ufocat{Qualities} with other dependent \ufocat{Individuals} under the term \ufocat{Moment}. This lets us describe a property's persistence through changes in its value. The Lean encoding in \cite{applont,coreartifact} gives these and other concepts a common formal setting: a modal layer interprets necessity and possibility over an S5 accessibility relation, and a \emph{signature} supplies the worlds, entities, and interpretations of the predicates. An \emph{axiom package} is then a Lean structure containing proofs that these interpretations satisfy the required propositions. The packages accumulate as the formalization progresses through the reference paper, ending in \code{UFOAxioms4}, the target of our certificates. For the finite models considered here, every world is accessible from every other world. The companion work proves derived theorems, constructs models establishing joint satisfiability, and checks that categories and relations can be populated together. This last check guards against vacuity: e.g., an implication about students would vacuously hold in a model with no students.
\vspace{-3mm}
\section{Modelling and Certification}\label{sec:use}
\vspace{-2mm}
\tool{} lets a modeller certify a small interpretation and then extend it without repeating the original declarations. We use \leanfile{LeanUfo/UFO/DSL/ConcreteExamples/ReuseRoleExtension.lean}{\code{ReuseRoleExtension.lean}} in \path{ConcreteExamples/} to show the full lifecycle of defining a model, extending it, and certifying it: first Mark is a person in two worlds, then the extended model makes him an employee in only one. \Cref{lst:role,lst:extension} reproduce these declarations in our DSL syntax. Unless given in full, implementation paths below are relative to \path{LeanUfo/UFO/DSL/}.

\begin{lstlisting}[caption={The parent model: Mark is a person in both worlds, \code{actual} and \code{future}.},label={lst:role}]
import LeanUfo.UFO.DSL.Syntax
open LeanUfo.UFO.DSL

ufo_model PersonLifecycleBase: UFO where
  worlds actual future(*@\codelinelabel{line:role-worlds}@*)
  things Person Mark(*@\codelinelabel{line:role-things}@*)
  given everywhere:(*@\codelinelabel{line:role-given}@*)
    ObjectKind(Person)
    Object(Mark)
    Mark :: Person(*@\codelinelabel{line:role-instance}@*)
  derive_relations(*@\codelinelabel{line:role-derive}@*)
  certify(*@\codelinelabel{line:role-certify}@*)
\end{lstlisting}

\paragraph{What the user specifies.}
\Cref{line:role-worlds,line:role-things} of \Cref{lst:role} put the \ufocat{Type} \code{Person} and the \ufocat{Individual} \code{Mark} in the same finite domain of \code{things} over two worlds. \code{ObjectKind(Person)} classifies Person as an \ufocat{Object Kind}, while \code{Object(Mark)} classifies Mark as an \ufocat{Object}. \Cref{line:role-instance} states instantiation. Because these facts fall within the \code{given everywhere} block on \Crefrange{line:role-given}{line:role-instance}, they hold in both \code{actual} and \code{future}. The formal interpretation treats the worlds as alternative situations with no temporal ordering, in accordance with \cite{ufo2022}. Before checking validity, the compiler adds classifications prescribed by UFO's \emph{taxonomy}, its hierarchy of categories: an \ufocat{Object}, for instance, is also an \ufocat{Individual}. Omitted primitive facts are then false. The \code{derive\_relations} command on \Cref{line:role-derive} computes these relations from their defining formulas, including disjointness and partitioning. E.g., disjoint \ufocat{Types} share no instance; a partition divides a \ufocat{Type}'s instances into groups, each instance belonging to exactly one group. These conventions give the checker a complete finite interpretation: e.g., Mark's person classification holds at both worlds, as required by the rigidity of his \ufocat{Kind}. Finally, \Cref{line:role-certify} requests certification of this property together with the other registered axioms: some hold vacuously because their categories, including \ufocat{Roles} and \ufocat{Qualities}, have no instances in this parent model.

\paragraph{Tool's return.}
Successful processing creates a semantic signature and a theorem
\begin{lstlisting}[xleftmargin=2.2em,framexleftmargin=1.7em]
PersonLifecycleBase.certified :
  UFOAxioms4 PersonLifecycleBase.sig
\end{lstlisting}
Here \code{sig} is the generated interpretation and \code{certified} proves that it satisfies \code{UFOAxioms4}, the complete axiom package of \cite{ufo2022} as mechanised in \cite{applont,coreartifact}. Other modules can import this theorem, while individual Boolean results and per-axiom proofs are also available. Modellers can further employ \tool{} to assert expected consequences of their facts: e.g., two \ufocat{Types} are \emph{disjoint} at a world when they share no instance there. Asserting disjointness asks the tool to check this condition at the specified worlds and prove it.

\paragraph{Extending an \tool{} model.}
We now extend \code{PersonLifecycleBase} with an employee \ufocat{Role}. The child declaration inherits Mark, Person, both worlds, and all parent facts. It adds a \ufocat{Type} \code{Employee}, declares that employees are persons through specialization, and makes Mark an employee in \code{actual}:

\begin{lstlisting}[basicstyle=\ttfamily\fontsize{7.5}{8.5}\selectfont,xleftmargin=1.5em,framexleftmargin=1.1em,xrightmargin=0pt,numbersep=.2em,caption={The child model adds a \ufocat{Role} to the certified parent.},label={lst:extension}]
ufo_model PersonWithEmploymentRole : UFO extends PersonLifecycleBase : UFO where(*@\codelinelabel{line:extension-parent}@*)
  things Employee
  given everywhere:
    Role(Employee)(*@\codelinelabel{line:extension-role}@*)
    ObjectType(Employee)(*@\codelinelabel{line:extension-objecttype}@*)
    Employee (*@$\sqsubseteq$@*) Person(*@\codelinelabel{line:extension-specialization}@*)
  given actual:
    Mark :: Employee(*@\codelinelabel{line:extension-instance}@*)
  derive_relations
  certify
\end{lstlisting}
\noindent
\Cref{line:extension-parent} of \Cref{lst:extension} identifies the certified parent from which the child inherits. \Cref{line:extension-role,line:extension-objecttype} classify Employee as a \ufocat{Role} played by \ufocat{Objects}. The specialization on \Cref{line:extension-specialization} requires every employee to be a person across worlds. As hinted before, \ufocat{Roles} are anti-rigid: each instance must possibly cease to instantiate the \ufocat{Role}. Mark meets this condition because \Cref{line:extension-instance} makes him an employee only in \code{actual}, while he remains a person in both worlds. The child's \code{certified} theorem establishes the axioms for the extended interpretation. Extensions can add entities, facts, and product-family witnesses, while retaining the parent's worlds and \code{derive\_relations} setting.

\paragraph{Reusing an earlier certificate.}
Each axiom in the child needs a proof, even with a certified parent. For each axiom, \tool{} attempts to reuse the parent's proof by proving that the parent and child Boolean checks return the same result (see \Cref{sec:reuse} for details). If reuse fails, it attempts a fresh check of the child: the diagnostic pane records which route succeeded. Replacing \code{certify} with \code{certify\_fresh} requests fresh certification for every axiom, allowing both routes -- fresh or carefully reused certificates -- on the same model.

\section{Semantic Target and Guarantees}\label{sec:semantics}
Certification establishes the generated interpretation satisfies encoded UFO axioms. To understand what this means for a user's model, we fix the finite semantics, then distinguish proved violation from unsuccessful search/proof attempt.

\subsection{Finite interpretations}
Let $W$ and $T$ be the positive numbers of declared \textit{worlds} and \textit{things}--e.g., as seen in the previous examples--indexed from $0$ to $W-1$ and from $0$ to $T-1$, respectively. Compilation in \leanfile{LeanUfo/UFO/DSL/Compiler.lean}{\path{Compiler.lean}} turns the DSL declaration into a \leandecl{LeanUfo/UFO/DSL/FiniteModel.lean}{\code{FiniteModel4}}{65} (\leanfile{LeanUfo/UFO/DSL/FiniteModel.lean}{\path{FiniteModel.lean}}), with finite world and entity domains, Boolean relations over their indices, and a \code{productFamilies} array of candidate dimension families for (a99): \Cref{sec:compilation} further details the compilation steps and table representation. All worlds can access each other, as per the chosen S5 framework in \cite{ufo2022}. In particular,
\(
M,w\models\Box\varphi\Longleftrightarrow
\forall v<W,\ M,v\models\varphi.
\)
Here $\Box\varphi$ encodes necessity of $\varphi$ as usual: the checker must establish it at every stored world. Object quantifiers range over the same $T$ things at each world, while predicates record which things exist and which \ufocat{Types} they instantiate there. In the \ufocat{Role} example, Mark remains in the domain even at a world where he is not an employee. Universal accessibility dictates the set of worlds to inspect: evaluating the formula still requires traversing that set, possibly inside other quantifier loops. The checker evaluates an ordered \emph{registry} of 113 checks covering the axioms of the underlying axiom package, i.e., \code{UFOAxioms4}. Some relations are defined directly by their characterizing formulas, so their obligations follow by construction. For example, \leanfile{LeanUfo/UFO/DSL/FiniteModel.lean}{\path{FiniteModel.lean}} defines \code{IsDisjointWith} to hold at a world exactly when both arguments are \ufocat{Types} and have no shared instance there. This is the right-hand side of UFO's axiom (a105), so unfolding the definition proves that axiom. A user assertion that two particular types are disjoint would however still require checking their classifications and instances. Note that categories may remain empty, as \ufocat{Qualities} do in our example above.

\subsection{Soundness, completeness, and the meaning of failure}
\paragraph{Soundness and completeness.} The Boolean checker \leandecl{LeanUfo/UFO/DSL/Checker/Axioms.lean}{\code{checkAxioms4}}{8518} in \leanfile{LeanUfo/UFO/DSL/Checker/Axioms.lean}{\path{Checker/Axioms.lean}} evaluates the registered axiom checks on a finite model and returns true only when every check succeeds. We write $\mathsf{check}(M)$ for its result on a finite model $M$ resulting from compilation and $\langle M\rangle$ for the corresponding semantic signature. Soundness connects this computational result to satisfaction of the encoded axioms, i.e.:
\(\label{eq:sound}
\mathsf{check}(M)=\mathsf{true}
\Longrightarrow
\ufo(\langle M\rangle),
\)
where $\ufo$ denotes \code{UFOAxioms4}. The theorem \leandecl{LeanUfo/UFO/DSL/Checker/Soundness.lean}{\code{checkAxioms4\_sound}}{4679} in \leanfile{LeanUfo/UFO/DSL/Checker/Soundness.lean}{\path{Checker/Soundness.lean}} combines the individual per-axiom soundness proofs. The same file also proves per-axiom completeness: under each theorem's stated assumptions, satisfaction of the axiom implies that its Boolean check returns true. Some completeness results require prerequisite axioms: for example, \leandecl{LeanUfo/UFO/DSL/Checker/Soundness.lean}{\code{checkAx73\_complete\_with\_prereqs}}{2031} assumes (a47), (a72), and (a75). Under the required premises, a false result establishes axiom's (a73) negation and can support a formal counterexample for the supplied interpretation.

\paragraph{Witness search for (a99).}
For some axioms, a failed witness search does not necessarily establish a violation. For example, for axiom (a99), a failed search may reflect missing candidate data instead of a violation of the axiom. This axiom describes a \ufocat{Quality Domain} through a product of dimensions: intuitively, a multidimensional value is represented by its coordinates. For each domain associated with a \ufocat{Quality Type} at a world, it requires a finite family of dimensions and associated \ufocat{Quality Types} satisfying its conditions. For example, a colour domain could use hue, saturation, and brightness dimensions, so that a colour value has three coordinates. A family satisfying the conditions is a \emph{witness} to the existential statement in (a99). The original formalisation allows families of arbitrary finite length $n$: each family is finite, but its length has no explicit bound, so the space of candidate families is potentially infinite. The checker, however, still searches a finite table of candidates stored with the model: finding a valid witness for every required domain, type, and world proves (a99) and if no stored candidate works for one such case, the check returns false. E.g., omitting a valid three-dimensional family from the table could make the colour-domain check fail even though that family would potentially satisfy the semantic requirement.

\paragraph{Completeness for (a99).}
Thus, to infer a violation from this failed search, we need to know that the model's \code{productFamilies} array supplies enough candidates. The condition \leandecl{LeanUfo/UFO/DSL/Checker/Soundness.lean}{\code{ProductFamily\allowbreak WitnessTable\allowbreak Complete}}{3752} states that, whenever the semantic axiom holds, this array of candidate families contains a valid witness for every required case, avoiding the requirement of storing every possible family. Under this condition, \leandecl{LeanUfo/UFO/DSL/Checker/Soundness.lean}{\code{checkAx99\_complete\_of\_\allowbreak witness\_table\_complete}}{3761} in \leanfile{LeanUfo/UFO/DSL/Checker/Soundness.lean}{\path{Checker/Soundness.lean}} proves that satisfaction of (a99) implies a true checker result. Consequently, a false result under the same condition implies that (a99) is false.

\paragraph{Interpreting a failed check.}
The implementation makes a separate proof attempt before reporting a semantic violation: after certification of an axiom fails, it asks Lean to prove that axiom's negation for the generated model. The reporting code in \leanfile{LeanUfo/UFO/DSL/Diagnostic/Analysis.lean}{\path{Diagnostic/Analysis.lean}} uses the outcome of this attempt (see \Cref{sec:diagnostics} for details). If Lean proves the negation, the report identifies a confirmed semantic counterexample. Continuing our example, if the attempt fails for (a99), the report instead explains that the checker only searches stored families and that failure to find a witness there does not establish a violation. In the colour example, the modeller should inspect whether a suitable colour family was supplied: the report itself does not prove that such an omitted family exists. For other axioms, an unsuccessful negation proof is reported as a resource-limit or unclassified proof failure, according to the errors returned by Lean. For example, reaching the proof-search limit leaves the axiom's truth unresolved (and clearly marked as such).

\section{Algorithms and Implementation}\label{sec:implementation}
\begin{figure}[!htb]
  \centering
  \begin{tikzpicture}[
    font=\small,
    box/.style={draw,rounded corners=2pt,align=center,text width=58mm,
        minimum height=10mm,inner sep=3pt},
    sourcebox/.style={box,fill=blue!8,draw=blue!60},
    processbox/.style={box,fill=teal!10,draw=teal!60},
    outputbox/.style={box,text width=40mm,fill=orange!12,draw=orange!70},
    proofbox/.style={box,text width=40mm,fill=black!5,draw=black!55},
    arr/.style={-{Latex[length=2.2mm]},thick},
    failarr/.style={arr,dashed},
    proofarr/.style={{Latex[length=1.6mm]}-{Latex[length=1.6mm]},densely dotted,thick,draw=black!65},
    lab/.style={font=\footnotesize,fill=white,inner sep=1pt,align=center}]
    \node[sourcebox] (source) at (0,.2) {\textit{Read the DSL model} (\Cref{sec:compilation})\\
      Parse the declaration and combine any inherited model content with its additions.};
    \node[outputbox] (invalid) at (6,.2) {\textit{Source error} (\Cref{sec:compilation})\\
      Reject invalid declarations.};
    \node[processbox] (resolve) at (0,-1.7) {\textit{Resolve the source} (\Cref{sec:compilation})\\
      Assign indices to names and expand\\facts over their declared worlds.};
    \node[processbox] (tables) at (0,-3.25) {\textit{Build relation tables} (\Cref{sec:compilation})\\
      Add implied classifications and store\\facts for direct lookup.};
    \node[processbox] (model) at (0,-4.8) {\textit{Prepare the model} (\Cref{sec:inherence-closure})\\
      Record which entities are connected\\by inherence paths.};
    \node[processbox] (assert) at (0,-6.35) {\textit{Check user assertions} (\Cref{sec:checks})\\
      Evaluate the expected facts and\\request proofs when they hold.};
    \node[outputbox] (assertfail) at (6,-6.35) {\textit{Assertion failure} (\Cref{sec:diagnostics})\\
      Explain the failed assertion\\or proof attempt.};
    \node[processbox] (checks) at (0,-8.25) {\textit{Certify the axioms} (\Cref{sec:checks,sec:reuse})\\
      Try reused or fresh proofs in order;\\stop later proof attempts on failure.};
    \node[outputbox] (diagnostic) at (6,-8.25) {\textit{Axiom diagnostic} (\Cref{sec:diagnostics})\\
      Classify the failure and explain it using model names.};
    \node[proofbox] (proofs) at (6,-10.35) {\textit{Lean proof processing} (\Cref{sec:checks,sec:trust})\\
      Construct and check proofs.};
    \node[processbox] (assemble) at (0,-10.7) {\textit{Assemble the certificate} (\Cref{sec:semantics})\\
      Combine the axiom proofs into\\\code{UFOAxioms4 Model.sig}.};
    \node[outputbox] (certificate) at (6,-12.25) {\textit{Certified model} (\Cref{sec:reuse})\\
      Return a certificate and allow manifest export.};
    \node[outputbox,text width=58mm] (assemblyfail) at (0,-12.45) {\textit{Certificate-construction error}\\
      Report that the individual proofs\\could not be combined.};
    \begin{scope}[on background layer]
      \node[draw=black!75,dashed,rounded corners=3pt,inner sep=2.5mm,
        fit=(resolve)(tables)(model)(assert)(checks)(assertfail)(diagnostic)]
      (costscope) {};
    \end{scope}
    \node[align=center,text width=40mm,font=\small] at (6,-4.3)
    {\textbf{Cost bounds} (\Cref{sec:cost})\\
      Count the algorithmic work\\inside this region.};
    \foreach \a/\b in {source/resolve,resolve/tables,tables/model,model/assert,
        assert/checks,checks/assemble}
    \draw[arr] (\a.south) -- (\b.north);
    \draw[failarr] (source.east) -- (invalid.west);
    \draw[failarr] (resolve.east) -- (invalid.south west);
    \draw[failarr] (tables.east) -| (invalid.south);
    \draw[failarr] (assert.east) -- (assertfail.west);
    \draw[failarr] (checks.east) -- (diagnostic.west);
    \draw[proofarr] (checks.south east) -- (proofs.north west);
    \node[lab] at (2,-9.55) {proof requests /\\outcomes};
    \draw[arr] (assemble.east) -- (certificate.north west);
    \draw[failarr] (assemble.south) -- (assemblyfail.north);
  \end{tikzpicture}
  \caption{From a declaration to certification or diagnosis. Solid arrows represent success, dashed arrows represent failures of that step. The grey dotted double arrow connects axiom certification to Lean: proof requests go to Lean and outcomes return back. Assertions and final assembly also use Lean proof processing. The dashed rectangle marks the algorithmic stages covered by the unit-cost bounds, with a separate bound for diagnostics; constructing and checking Lean proofs is outside these bounds.}
  \label{fig:workflow}
\end{figure}
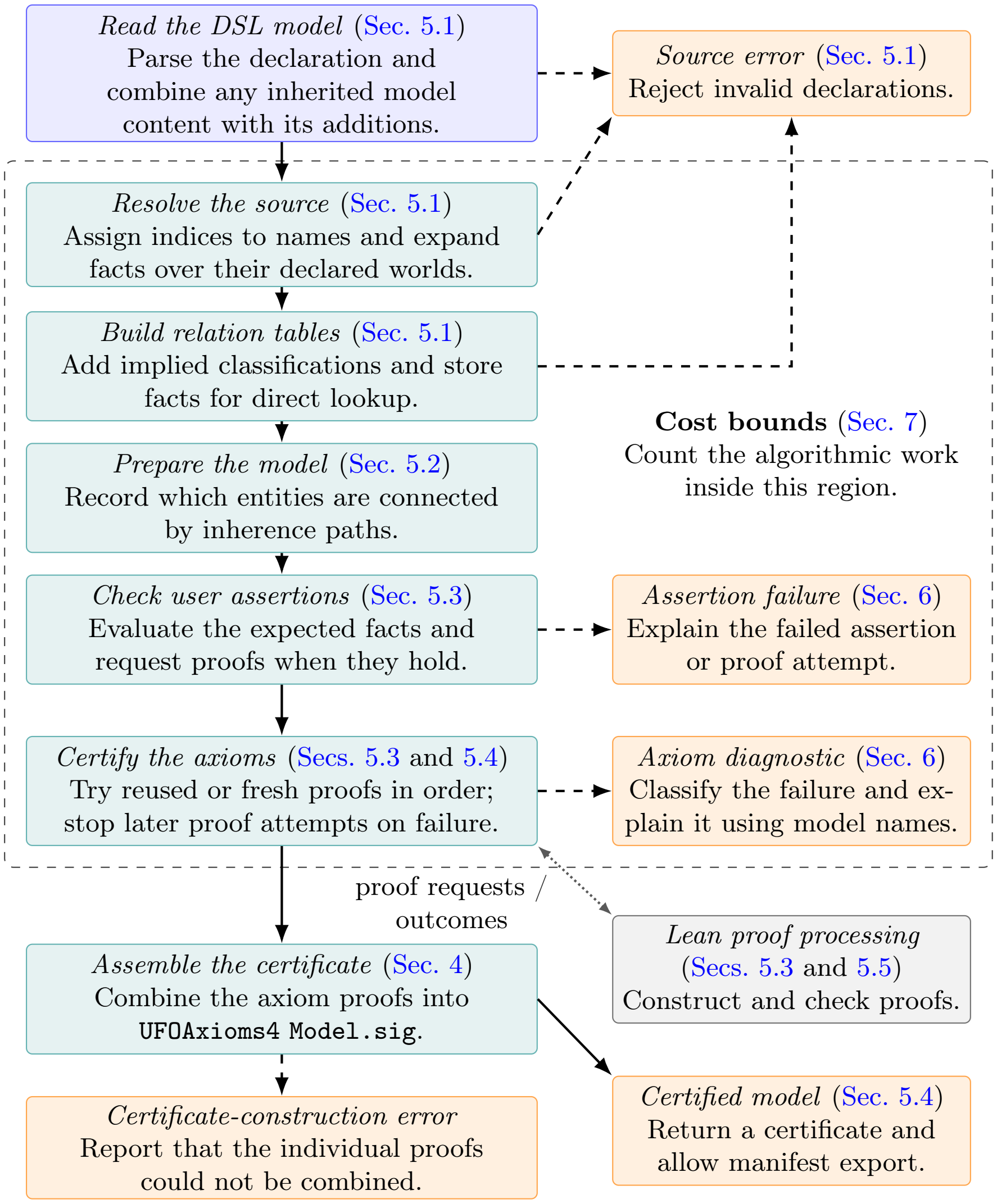

The implementation parses DSL syntax and compiles it into data that the checker can query directly, then constructs proofs of the successful checks. Table representations avoid searching the source facts repeatedly, and precomputed reachability avoids repeated path searches. Proof construction has different needs from execution, so the implementation also retains a compact representation of the same model. \Cref{fig:workflow} (on page \pageref{fig:workflow}) shows how these stages lead to a certificate or to diagnostic feedback.

\subsection{Compilation and tables}\label{sec:compilation}
The grammar in \leanfile{LeanUfo/UFO/DSL/Frontend/SurfaceSyntax.lean}{\path{Frontend/SurfaceSyntax.lean}} recognizes DSL commands, and \leanfile{LeanUfo/UFO/DSL/Syntax.lean}{\path{Syntax.lean}} supplies structured declarations to \leanfile{LeanUfo/UFO/DSL/Compiler.lean}{\path{Compiler.lean}}. The compiler replaces names with numeric indices and expands each fact over its declared worlds; for example, \code{given everywhere} supplies a copy at every world. It then adds the classifications implied by UFO's category hierarchy: for example, \code{Object(Mark)} also classifies Mark as a \ufocat{Substantial}, an \ufocat{Endurant}, and a \ufocat{Concrete Individual} at the same world. This expansion follows the parent categories recursively within the fact's world scope; it does not copy a classification to other worlds. The compiler also adds reflexive specialization: whenever an entity appears as the type in an instantiation fact, it inserts that entity's specialization of itself at every world, as required by (a5). Thus \code{Mark :: Person} supplies \(\code{Person}\sqsubseteq\code{Person}\) in both worlds of our running example. It stores relations in flat Boolean arrays: the relation, entities, and world determine a cell, so each query reads its answer directly. For successfully compiled input and valid indices, the lookup theorems in \leanfile{LeanUfo/UFO/DSL/Compiler/VerifiedModel.lean}{\path{Compiler/VerifiedModel.lean}} show that reading these cells gives the same answers as querying the compiled facts. Direct access has an upfront cost: the compiler initializes a cell for every possible combination of entities and world for each stored relation, even when most cells are false. Thus a short list of declared facts can still require large tables. \Cref{app:representation} gives the table sizes and compilation-cost assumptions (used in \Cref{sec:cost}). In particular, the cost model counts each operation on the map from source names to indices as one step, without modelling the cost of hashing or comparing name strings.

\subsection{Inherence closure}\label{sec:inherence-closure}
The checker follows chains of inherence to identify ultimate bearers. Recall that a flower's particular colour is a \ufocat{Quality}, hence a \ufocat{Moment}, that inheres in the flower. More generally, if a \ufocat{Moment} $m$ inheres in another \ufocat{Moment} $q$, which inheres in $b$ at the same world, then a path connects $m$ to $b$. The relation \(\ufopred{MomentOf}(m,b)\) holds when such a path contains at least one inherence link. An ultimate bearer is an endpoint that is not itself a \ufocat{Moment}, as the flower is for its colour. For each world, the compiler uses Warshall's algorithm~\cite{warshall1962} to record which pairs of entities are connected by paths, without changing the original direct-inherence relation, thus the path from $m$ through $q$ to $b$ does not add a direct \(\ufopred{InheresIn}(m,b)\) fact. Stored path information also supports diagnostics. The counted algorithm and proof in \leanfile{LeanUfo/UFO/DSL/Complexity/Closure.lean}{\path{Complexity/Closure.lean}} give an $O(WT^3)$ construction bound, where $W$ counts worlds and $T$ entities/things. Subsequent reachability queries read a single cell. A separate correctness theorem in \leanfile{LeanUfo/UFO/DSL/Checker/Soundness.lean}{\path{Checker/Soundness.lean}} proves that, for distinct entities $m$ and $b$, the Warshall lookup returns true exactly when \(\ufopred{MomentOf}(m,b)\) holds in the model's semantic interpretation. The requirement $m\neq b$ excludes zero-link paths: the table marks every entity as reachable from itself, whereas \(\ufopred{MomentOf}\) requires at least one inherence link. When checking an ultimate bearer of a \ufocat{Moment}, the endpoints are necessarily distinct: the starting entity is a \ufocat{Moment}, and the candidate bearer must not be one. The correctness theorem requires no assumption that the input graph is acyclic. \Cref{app:representation} explains how the algorithm builds the reachability table and how the Lean implementation follows this construction.

\subsection{Finite checks and proof construction}\label{sec:checks}
Before checking the axioms, code in \leanfile{LeanUfo/UFO/DSL/Certificate/Checking.lean}{\path{Certificate/Checking.lean}} checks user assertions about derived relations, such as the disjointness assertion described in \Cref{sec:use}. It first evaluates them on the compiled model, then, if none fails, \leanfile{LeanUfo/UFO/DSL/Syntax.lean}{\path{Syntax.lean}} asks Lean to prove their conjunction. A failed assertion or proof attempt produces a diagnostic and prevents axiom certification from starting. The checker in \leanfile{LeanUfo/UFO/DSL/Checker/Axioms.lean}{\path{Checker/Axioms.lean}} traverses finite domains, stopping a universal check at its first false result and an existential check at its first witness. This \emph{short-circuit evaluation} avoids work once the answer is known. Certification stops at the first failed axiom: for each successful check, the implementation uses native evaluation of the compiled checker to construct a proof, then submits the generated declaration to Lean.

\paragraph{Two lookup representations.}
Dense arrays support direct queries during execution, but expanding them during proof construction can be expensive. The implementation therefore also keeps \emph{sparse} lookup definitions: they test whether a query matches a compiled fact, without listing all the false table cells. For example, in \code{PersonLifecycleBase}, Person and Mark have indices 0 and 1, and \code{actual} and \code{future} have indices 0 and 1. The declaration \code{Mark :: Person} everywhere contributes entries $(1,0,0)$ and $(1,0,1)$, recording the instance, its type, and the world. The sparse lookup tests the query against these entries, while the dense lookup reads the corresponding Boolean cell. Both return true for Mark instantiating Person in \code{actual}. \leanfile{LeanUfo/UFO/DSL/Compiler.lean}{\path{Compiler.lean}} packages the sparse operations in \leandecl{LeanUfo/UFO/DSL/Compiler.lean}{\code{verifiedLookups}}{3184}, which requires a proof that they agree with the dense operations for the same tables and domain sizes. Successful compilation supplies this proof through \leandecl{LeanUfo/UFO/DSL/Compiler/VerifiedModel.lean}{\code{compileModelSource\_ok\_lookups\_agree}}{810} in \leanfile{LeanUfo/UFO/DSL/Compiler/VerifiedModel.lean}{\path{Compiler/VerifiedModel.lean}}. The compiler rewrite itself is:
\begin{lstlisting}[caption={A proved replacement of sparse lookups by dense lookups during Lean compilation, as implemented in \leandecl{LeanUfo/UFO/DSL/Compiler.lean}{\code{Compiler.lean}}{3196}.},label={lst:lookup-replacement}]
@[csimp] theorem verifiedLookups_eq_dense :(*@\codelinelabel{line:lookup-csimp}@*)
    verifiedLookups = verifiedLookupsDense := by
  funext worldCount thingCount tables agreement
  exact agreement
\end{lstlisting}
The \code{csimp} attribute on \Cref{line:lookup-csimp} registers this equality for Lean's compiler: Lean retains the sparse definition when unfolding terms to construct proofs, while compiled execution uses the dense version. This means that proof construction can work with compact fact-based definitions instead of expanding large arrays, executable relation queries use direct indexed access instead of searching the facts, and the replacement preserves the lookup results on which the proofs rely. The operation counts detailed in \Cref{sec:cost} follow the dense executable path, and exclude proof processing.

\subsection{Reuse and certificate exports}\label{sec:reuse}
As seen in \Cref{sec:use}, a DSL model extension can reuse a parent's successful axiom check, but the parent's certificate alone does not validate by itself the correctness of the extended model. \leanfile{LeanUfo/UFO/DSL/Certificate/Reuse.lean}{\path{Certificate/Reuse.lean}} identifies candidate proofs for reuse by comparing the declarations or the relation tables relevant to that axiom: it must then be proved that the parent and child checks return the same result. Writing these results as $b_p$ and $b_c$, for parent and child models respectively, \leanfile{LeanUfo/UFO/DSL/Certificate/Checking.lean}{\path{Certificate/Checking.lean}} combines $b_c=b_p$ with the parent's proof of $b_p=\mathsf{true}$ to obtain $b_c=\mathsf{true}$. Checker soundness turns this result into a proof of the axiom for the child.

If reuse fails, the artifact attempts a fresh proof. \leanfile{LeanUfo/ExportCertificates.lean}{\path{LeanUfo/ExportCertificates.lean}} allows users to export a \emph{manifest} listing proof declarations, check status, and reuse origins. \leanfile{LeanUfo/ValidateCertificate.lean}{\path{LeanUfo/ValidateCertificate.lean}} rebuilds the proof module, checks the final certificate types, compares manifest metadata, and checks that the listed per-axiom declarations exist. The manifest must therefore accompany that module, and does not work as a standalone proof.

\subsection{Trust boundaries of proved results}\label{sec:trust}
The checker soundness and completeness results in \Cref{sec:semantics}, with the correctness proofs for compiled tables and inherence reachability, establish guarantees about the generated finite model under their stated assumptions. However, it is important to note that they do not verify the entire translation from DSL source text to displayed results. For successfully compiled input and valid indices, \leanfile{LeanUfo/UFO/DSL/Compiler/VerifiedModel.lean}{\path{Compiler/VerifiedModel.lean}} proves that table reads agree with the compiled facts and that the stored reachability answers match the inherence graph. The frontend parses DSL text and generates Lean declarations, however no theorem verifies this entire translation. Generated certificates also use native evaluation, which runs compiled computations to justify proof steps, so they rely on that mechanism and compiler as well as Lean's kernel and logical foundations.

\section{Diagnostics}\label{sec:diagnostics}
A failed check should explain which part of the DSL model needs attention. \tool{} first attempts to prove the failed axiom's negation, then separately searches the supplied interpretation for entities and worlds that explain failure.

\begin{figure}[!htb]
  \centering
  \begin{minipage}[t]{.435\textwidth}
    \vspace{0pt}
    \small\textbf{DSL declaration}
    \begin{lstlisting}[basicstyle=\ttfamily\footnotesize,xleftmargin=1.8em,framexleftmargin=1.35em,xrightmargin=0pt,numbersep=.45em]
ufo_model StudentEnrollment
    : UFO where
  worlds current future
  things Enrollment Bobs_Enrollment
  given everywhere:
    ObjectKind(Enrollment)
  given future:
    Object(Bobs_Enrollment)(*@\codelinelabel{line:failed-object}@*)
    Bobs_Enrollment :: Enrollment(*@\codelinelabel{line:failed-instance}@*)
  derive_relations
  certify
\end{lstlisting}
  \end{minipage}\hfill
  \begin{minipage}[t]{.535\textwidth}
    \vspace{0pt}
    \small\textbf{Diagnostic excerpts}\par\smallskip
    \includegraphics[width=.914\linewidth,trim=804bp 210bp 168bp 122bp,clip]{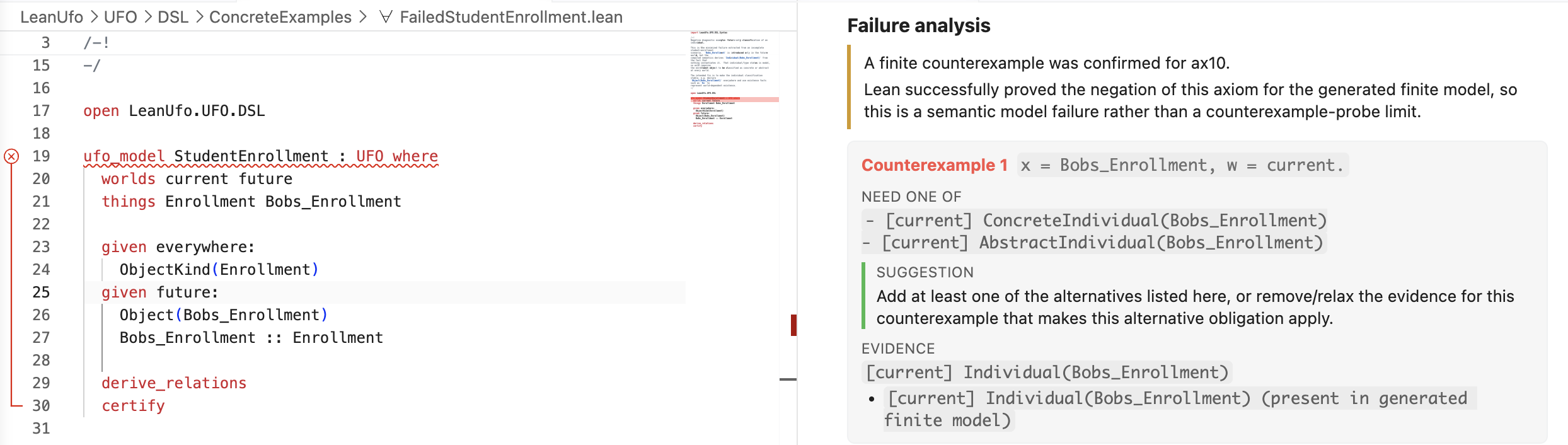}\par\smallskip
    \textit{Need one of}\par
    \includegraphics[width=.955\linewidth,trim=776bp 152.5bp 184bp 165bp,clip]{figures/counterexample-pane.png}\par\smallskip
    \textit{Evidence}\par
    \includegraphics[width=.765\linewidth,trim=762.5bp 49bp 254bp 287bp,clip]{figures/counterexample-pane.png}
  \end{minipage}
  \caption{The declaration in \leanfile{LeanUfo/UFO/DSL/ConcreteExamples/FailedStudentEnrollment.lean}{\code{FailedStudentEnrollment.lean}} and excerpts of its confirmed counterexample to (a10). The assignment identifies the entity and world for both missing classification alternatives and the supporting \ufocat{Individual} fact. Repeated world prefixes and the suggestion text are omitted.}\label{fig:counterexample-pane}
\end{figure}

\paragraph{Confirming and explaining a violation.}
\leanfile{LeanUfo/UFO/DSL/Diagnostic/Analysis.lean}{\path{Diagnostic/Analysis.lean}} reports a confirmed counterexample only when Lean proves the negation of the axiom under analysis: an unsuccessful attempt leaves the semantic question marked as unresolved. \Cref{fig:counterexample-pane} showcases the diagnostic report for a found counterexample: \Cref{line:failed-object,line:failed-instance} declare \code{Bobs\_Enrollment} an \ufocat{Object} and an instance of \code{Enrollment} only in \code{future}, yet its \ufocat{Individual} classification holds in \code{current} too. Neither concrete nor abstract classification holds there, violating (a10), which requires, for every entity $x$ and world $w$, $\ufopred{Individual}(x,w) \leftrightarrow \ufopred{ConcreteIndividual}(x,w) \lor \ufopred{AbstractIndividual}(x,w)$.

To explain the violation, \leanfile{LeanUfo/UFO/DSL/Diagnostic/AxiomAnalysis.lean}{\path{Diagnostic/AxiomAnalysis.lean}} tries entities and worlds for the axiom's outer universally quantified variables, then examines which part of the formula fails. For an implication, it records the facts making the premise true and investigates the unmet conclusion. In \Cref{fig:counterexample-pane}, the assignment is $x=\code{Bobs\_Enrollment}$ and $w=\code{current}$: the individual classification holds, but both required alternatives are false. Derived predicates are evaluated from their definitions, while selected axioms use dedicated searches, including analysis of inherence paths.

\paragraph{Presenting the explanation.}
\leanfile{LeanUfo/UFO/DSL/Diagnostic/Widget.lean}{\path{Diagnostic/Widget.lean}} extends Lean's Infoview, the editor pane that displays proof information, with a React-based widget. The code processing the model declaration supplies the widget with the checking results, allowing modellers to inspect facts and diagnostics alongside their source. The renderer replaces numeric entity and world indices with the names used in the DSL declaration. In our example (\Cref{fig:counterexample-pane}), the two missing classifications appear under \emph{Need one of}, with the \ufocat{Individual} fact as evidence. Suggestions identify possible edits but are not verified repairs: the model must be checked again. The pane also distinguishes \emph{Fresh} from \emph{Reused} proofs in per-axiom rows and identifies reused declarations (\Cref{sec:reuse}). User assertions are checked before axioms and can also produce diagnostics (details in \Cref{app:regressions}).

\section{Operational Cost Guarantees}\label{sec:cost}
UFO axiomatisation stands on quantified S5 modal logic, and satisfiability in propositional S5 is already NP-complete~\cite{ladner1977}. For first-order quantified S5, where variables range over entities, unrestricted satisfiability is undecidable, even when predicates are unary~\cite{kripke1962}. \tool{} is however concerned with checking the finite interpretation supplied by the modeller, with its worlds, entities, and relations already specified. Our question thus becomes how the checking work grows with that input while the 113-check axiom registry stays fixed. In other words, this is a question of \emph{data complexity}: the model varies, but the formulas do not. Evaluating a fixed first-order formula on an explicit finite relational structure takes polynomial time~\cite{kolaitisvardi2007}, with modal operators evaluated over the supplied worlds: fixed-formula checking is thus tractable in data complexity. In this section, we establish polynomial bounds for the implemented workflow, including inherence reachability and the search over stored (a99) witness candidates. To connect the bounds to the code, we record operation counts alongside computed answers and prove how the counts compose when building relation tables and inherence reachability, evaluating the registered checks, and producing diagnostics. Resulting guarantees thus describe the work of the implementation under specified unit-cost operations, Lean's proof-construction/kernel-checking are excluded.

\paragraph{Counting executable work.}
The basic idea is to return an operation count alongside the usual answer, following the approach of cost-aware semantics in~\cite{niu2022}. A computation of type \leandecl{LeanUfo/UFO/DSL/Complexity/CostModel.lean}{\code{Costed}}{28}~$A$ therefore produces a pair in $A\times\mathbb{N}$: its \code{value} and its \code{cost}. Each algorithm charges selected operations, including comparisons, Boolean tests, loop iterations, table reads and writes, and emitted report items. When one computation calls another, it adds the callee's cost to its own. \Cref{lst:costed} shows the counted conjunction from \leanfile{LeanUfo/UFO/DSL/Complexity/CostModel.lean}{\path{Complexity/CostModel.lean}} as an example of the approach: the specialization evaluator in \leanfile{LeanUfo/UFO/DSL/Checker/Axioms.lean}{\path{Checker/Axioms.lean}} uses it to check that both arguments are \ufocat{Types} before comparing their instances across worlds.

\begin{lstlisting}[caption={\leandecl{LeanUfo/UFO/DSL/Complexity/CostModel.lean}{Counted conjunction from the implementation.}{79}},label={lst:costed}]
structure Costed ((*@$\alpha$@*) : Type u) where
  value : (*@$\alpha$@*)
  cost : Nat

def andThen (left : Costed Bool)
    (right : Unit (*@$\to$@*) Costed Bool) : Costed Bool :=(*@\codelinelabel{line:costed-right}@*)
  if left.value then(*@\codelinelabel{line:costed-if}@*)
    let r := right ()
    (*@$\langle$@*)r.value, left.cost + 1 + r.cost(*@$\rangle$@*)
  else
    (*@$\langle$@*)false, left.cost + 1(*@$\rangle$@*)(*@\codelinelabel{line:costed-end}@*)
\end{lstlisting}
\noindent
\Cref{line:costed-right} makes the right operand a function, and \Crefrange{line:costed-if}{line:costed-end} evaluate it only when the left answer is true; both branches charge one Boolean test. If the left computation costs 2 and the right would return true at cost 5, a false left answer gives $\langle\mathsf{false},3\rangle$; a true one gives $\langle\mathsf{true},8\rangle$: thus the count follows the executed branch. The lemma \leandecl{LeanUfo/UFO/DSL/Complexity/CostModel.lean}{\code{andThen\_value}}{183} proves that ignoring the operation count leaves exactly the result of ordinary Boolean conjunction (this removal of the count is also known as \emph{erasure}). The lemma \leandecl{LeanUfo/UFO/DSL/Complexity/CostModel.lean}{\code{andThen\_cost\_le}}{151} bounds the cost by $L+1+R$ when the operands cost at most $L$ and $R$. Quantifier and per-axiom bounds compose in the same way (\Cref{app:checker-cost}). Actual counts may decrease when an added fact supplies an earlier witness, but the size-based upper bounds remain monotone.

\paragraph{Input sizes and proved bounds.}
The bounds include the data the algorithms construct and inspect. In \leanfile{LeanUfo/UFO/DSL/Complexity/Metrics.lean}{\path{Complexity/Metrics.lean}}, the source-size measure $N$ counts both declarations and the storage they require: worlds, things, name references, expanded facts, relation-table cells, and the dimensions, types, and coordinate projections used by product-family witnesses, where a projection selects one coordinate from a tuple-like entity. For an extension, $N$ is the larger of the parent's measure and the child's after incorporating inherited declarations. The compiled-model measure $n$ includes stored relations, witnesses, and reachability data. Thus, in \Cref{tab:bounds}, $N$ is this source-size measure, $n$ the compiled-model size, $W$ the number of worlds, $T$ the number of entities/things, and $D$ the cost bound for the selected diagnostic report, with $D=0$ on success.

\begin{table}[!htb]
  \centering
  \caption{Proved operation-count bounds.}\label{tab:bounds}
  \begin{tabular}{@{}l@{\hspace{1em}}l@{}}
    \toprule Operation                                  & Upper bound                 \\\midrule
    Compile declarations into relation tables           & $511N^4$                    \\
    Compute inherence reachability in all worlds        & $W(23T^3+48T^2+5T+3)$       \\
    Evaluate all 113 axiom checks                       & $8367n^8$                   \\
    Compile, check, and produce the selected diagnostic & $49\,737\,434\,938N^{16}+D$ \\
    \bottomrule
  \end{tabular}
\end{table}
\noindent These bounds connect the polynomial checking behaviour expected from the literature to the implemented algorithms, accounting also for model compilation and diagnostic generation; practical viability is further assessed in \Cref{sec:evaluation} with a suite of benchmark models and timed runs. The workflow theorem assumes successful compilation into nonempty domains and follows derived-assertion processing, calls to the native checker, bounded retries, and the selected diagnostic. To apply this bound, every checker call must return the same Boolean answer and incur the same counted cost as a registered checker for which we have proved a bound. For proof attempts, the cost model is given only the outcome---success or failure---and counts the surrounding work, such as deciding whether to retry or generate a diagnostic: it does not count Lean's work in constructing or checking the proof itself. The checker and workflow bounds in \Cref{tab:bounds} are proved in \leanfile{LeanUfo/UFO/DSL/Complexity/Theorems.lean}{\path{Complexity/Theorems.lean}} and \leanfile{LeanUfo/UFO/DSL/Complexity/Certification.lean}{\path{Complexity/Certification.lean}}, respectively, while \leanfile{LeanUfo/UFO/DSL/Compiler.lean}{\code{Compiler.lean}} provides the bound for constructing the stored inherence closure. \Cref{app:workflow-cost} derives the workflow bound in \Cref{tab:bounds} by adding the costs of compilation, the registered axiom checks, and diagnostic generation. For diagnostics, a fixed formula has polynomial evaluation cost in the model size. If the formula is also allowed to grow, deeper quantifier nesting can increase the exponent, so the result does not give a polynomial bound in the combined size of formula and model: \Cref{app:diagnostic-cost} gives the formula-dependent bound and proof. These bounds count dense-table execution after parsing and merging inherited declarations, treating each name-map operation as one step. Memory-allocation overhead, Lean declaration/proof processing are excluded.

\section{Experimental Evaluation and Tests}\label{sec:evaluation}
We evaluate \tool{} on expressive capability w.r.t. source-paper-like examples from \cite{ufo2022}, acceptance/rejection of intended (test) cases, and their checking in useful time. \tool{} has no previous release, and the closest UFO tools use different inputs and establish different guarantees (see \Cref{sec:related}), so we report its absolute performance instead of cross-tool runtimes. \code{LEANUFO\_PERFORMANCE\_TESTS=10 lake test} runs the regression suite, one unmeasured preliminary run to reduce first-use effects, and ten measured repetitions, setting the flag to 1 instead gives a smoke run. The machine used for evaluation is an Apple M4 Pro (10 performance and 4 efficiency cores), with 48\,GiB RAM, macOS 26.6.2, and Lean/Mathlib 4.34.0. Each example file in the timed runs ran in a fresh process with prebuilt dependencies. All executable examples produced their expected outcomes, with 18 of the 25 certifying declarations averaging under one second, while the most expensive averaged 127.4 seconds. \Cref{tab:evaluation-overview} summarizes the full evaluation plus limitations; \Cref{app:protocol,app:measurements} give details and full measurements.
Code and reproduction materials are linked in the \hyperref[sec:code-availability]{Data Availability} statement.

\begin{table}[htbp]
  \caption{Evaluation summary. Model outcomes held in every measured repetition. Times are ranges of per-declaration means, including proof processing. Formula agreement is a separate regression check.}\label{tab:evaluation-overview}
  \small
  \setlength{\tabcolsep}{4pt}
  \begin{tabularx}{\textwidth}{@{}lrY@{}}
    \toprule Test group & Coverage & Result \\\midrule
    Source scenarios & 5 scenarios & 4 adapted; \textit{concept evolution} unsupported. \\
    Certification & 25 declarations & All certify; 0.515--127.4\,s; 18 below 1\,s. \\
    Counterexamples & 6 declarations & All confirmed; 0.100--0.566\,s. \\
    Certificate reuse & 3 pairs & No observed speedup over fresh checking. \\
    Generated workloads & 30 inputs & Targeted checks pass; counts repeat exactly. \\
    Formula agreement & 20,800 checks & Diagnostics and checkers agree on test inputs. \\
    \bottomrule
  \end{tabularx}
\end{table}

\paragraph{Examples from the reference axiomatization.}
Four scenarios adapted from Guizzardi et al.~\cite{ufo2022} complete certification (\Cref{tab:examples}). They express selected features from the examples in their respective paragraph of \cite{ufo2022}: one table component, alternating teacher \ufocat{Roles}, a flower's changing colour / distance structure, and a walk's changing \ufocat{Phase}. \Cref{app:scenario-coverage} explains omitted context and classifications. \textit{Concept evolution} remains unsupported and highlights one limitation of the current implementation: its \ufocat{Types}-of-\ufocat{Types} distinctions exceed DSL representation.

\providecommand{\ufosourcecitation}{\href{https://doi.org/10.3233/AO-210256}{Guizzardi et al.\ (2022)}}
\begin{table}[htbp]
  \caption{Source-paper cases adapted from the reference axiomatization in \ufosourcecitation: worlds $W$, things $T$, and certification time
    from structured compilation through proof processing (seconds, mean $\pm$ SD).
    ``n/a'' denotes unsupported input.}
  \label{tab:examples}
  \begin{tabularx}{\textwidth}{@{}lrrYr@{}}
    \toprule Source case & $W$ & $T$ & Encoded phenomenon                 & Time (s)          \\\midrule
    Table, \S4.1         & 3 & 4 & Constitution and demolition        & $1.735 \pm 0.051$ \\
    School, \S4.2        & 2 & 4 & Alternating teacher \ufocat{Roles} & $1.045 \pm 0.034$ \\
    Flower, \S4.3        & 2 & 10 & Changing colour values             & $88.33 \pm 0.82$ \\
    Walk, \S4.4          & 2 & 6 & Change between \ufocat{Phases}     & $4.64 \pm 0.10$ \\
    Evolution, \S4.5     & --  & --  & Higher-order classification        & n/a               \\
    \bottomrule
  \end{tabularx}
\end{table}

\paragraph{Certification, diagnosis, reuse, tests.}
The model timings summarized in \Cref{tab:evaluation-overview} cover compilation through certificate or diagnostic generation, including Lean's proof processing, which the cost bounds exclude. The flower and relator examples dominate certification time, averaging 88.33 and 127.4 seconds. Whole-file means, which additionally include startup, imports, and all declarations, range from 1.714 to 129.2 seconds. \Cref{tab:all-model-times,tab:file-times} report both measures. Reuse-enabled extensions were not faster than their fresh-check variants. The full regression suite in \path{LeanUfo/Test/} passed: DSL examples test expected certification or rejection at a specified axiom, while extension tests check reuse of unchanged proofs and rechecking of affected obligations. Export tests check rejection of incomplete or altered certificate manifests. Separately, generated fact tables check that diagnostic formulas and Boolean checkers agree on which axioms hold, guarding against explanations based on different conditions (last row of \Cref{tab:evaluation-overview}, \Cref{app:regressions}).

\paragraph{Algorithmic work and elapsed time.}
To measure selected algorithms as their inputs grow, \leanfile{LeanUfo/ComplexityBenchmarks.lean}{\path{LeanUfo/ComplexityBenchmarks.lean}} generates five input patterns: sparse facts, dense parthood, cyclic inherence, product witnesses, and projection tables. Each pattern is generated at six entity counts, $T\in\{2,3,5,9,17,33\}$, giving 30 one-world inputs (\Cref{tab:probe-details}). We time compilation into relation tables and reachability, construction of the finite-model representation, Boolean axiom checking, and a separately timed operation chosen for each workload, such as recomputing inherence reachability or searching product-family witnesses (\Cref{tab:stage-times}). These inputs omit facts needed for valid UFO models, so aggregate rejection is expected. Selected operations run independently, preventing early rejection from skipping the work being measured and axiom times measure early rejection. Timings exclude parsing and proof construction, but include cost instrumentation and targeted-result validation. \Cref{tab:counts,tab:synthetic-times} report details.

\begin{table}[htbp]
  \caption{Algorithm timings at $T=33$ and one world (mean $\pm$ SD), in milliseconds except model construction, in microseconds. Compilation builds relation tables and reachability; model construction assembles the finite model; axiom checking stops at rejection. The targeted operations scan unary \ufocat{Endurant} entries (Sparse), scan binary parthood entries (Dense), recompute inherence reachability (Cyclic), search all stored product families (Product), or read and validate every tuple--slot projection (Projection). Lean proof construction is excluded.}\label{tab:stage-times}
  \centering
  \small
  \setlength{\tabcolsep}{3pt}
  \begin{tabular}{@{}lrrrr@{}}
    \toprule Family & Compilation       & Model construction & Axiom checking   & Targeted operation    \\\midrule
    Sparse          & $3.97 \pm 0.14$ & $1.02 \pm 0.50$ & $23.58 \pm 0.67$ & $0.00124 \pm 0.00035$ \\
    Dense           & $4.60 \pm 0.13$ & $1.7 \pm 1.1$ & $24.48 \pm 0.29$ & $0.0158 \pm 0.0013$ \\
    Cyclic          & $3.984 \pm 0.087$ & $1.56 \pm 0.34$ & $23.24 \pm 0.62$ & $3.85 \pm 0.17$ \\
    Product         & $3.965 \pm 0.074$ & $71.4 \pm 5.0$ & $23.09 \pm 0.21$ & $0.0097 \pm 0.0045$ \\
    Projection      & $4.09 \pm 0.10$ & $1.28 \pm 0.45$ & $23.46 \pm 0.36$ & $0.0223 \pm 0.0028$ \\
    \bottomrule
  \end{tabular}
\end{table}

\noindent At $T=33$, compilation averaged 3.96--4.60\,ms and early-exit checking 23.09--24.48\,ms. Reachability recomputation averaged 3.85\,ms, while the other targeted operations took microseconds. These measurements complement the counted bounds, and testify feasibility of the proposed workflow/algorithms. However, these six sizes across five families do not establish large-scale scalability.

\section{Comparison with Closest Approaches}\label{sec:related}
The closest approaches support ontology exploration, reasoning, and authoring: we compare their tasks and guarantees with \tool{}'s finite-instance certification.

\paragraph{Alloy: exploring possible interpretations.}
Braga et al.~\cite{braga2010} translate OntoUML schemas into Alloy~\cite{jackson2012} to explore populations and find assertion counterexamples within a size bound. Guizzardi et al.~\cite{ufob2013} visualize generated UFO-B instances to assess ontological adequacy. These workflows explore permitted interpretations, while \tool{} checks the one compiled from the user's DSL declarations. Its certificate or confirmed counterexample concerns axiom satisfaction or violation within that instanciated interpretation.

\paragraph{UFO-B in description logic.}
Benevides et al.~\cite{sroiq2019} derive maximal axiom subsets satisfying SROIQ restrictions and test their OWL 2 DL encodings with assertions from Alloy-generated instances. They ask whether the translated theories admit those examples, while \tool{} certifies a specified interpretation against its companion modal theory, focusing on UFO-A and not on UFO-B.

\paragraph{gUFO: reasoning and graph validation.}
gUFO supports OWL inference, consistency checking, and SHACL constraints~\cite{gufo2026}. OWL consistency allows facts or individuals beyond those supplied~\cite{owlprimer}, while \tool{} fixes the domains and treats primitive entries absent after compilation as false. SHACL checks a supplied graph against constraints~\cite{shacl}, a task closer to ours. Passing establishes graph conformance; \tool{} instead proves \code{UFOAxioms4} for a world-indexed interpretation. The guarantees concern different representations and constraints.

\paragraph{Tonto: textual authoring and reuse.}
Tonto provides textual OntoUML schemas, editor checks, package imports, and OntoUML-server analysis~\cite{tonto2024}. It reuses ontology definitions, while \tool{} supports extensions that inherit concrete instance facts and reuse axiom proofs after Lean verifies agreement between parent and child checks.

\paragraph{Proof assistants and solvers.}
Isabelle/HOL proofs and countermodels have been used to examine UFO-A assumptions~\cite{nicola2021}. Work in~\cite{applont} is closer to this, in supplying \tool{}'s theory: here we automate instance certification. SMTCoq checks external SAT/SMT proof traces in Coq~\cite{smtcoq}, and IsaRare proves SMT rewrite rules sound in Isabelle/HOL~\cite{isarare}. \tool{} instead directly evaluates finite interpretations and certifies their axiom satisfaction.

\section{Limitations and Conclusions}\label{sec:conclusion}
\paragraph{Limitations.} \tool{}'s seminal implementation exposes several limitations. Certification establishes satisfaction of the encoded theory for a supplied finite interpretation, but its adequacy and the theory's semantic choices and repairs~\cite{applont} still require further ontological judgement. The DSL lacks level-sensitive \ufocat{Type} classification, as highlighted by experiments in \Cref{tab:examples}. Frontend and presentation checks are still regression-based and not proved correct, and operation counts exclude proof processing (\Cref{sec:semantics,sec:cost}). Furthermore, experiments establish feasibility on the tested examples, but not large-scale performance: mean certification time reaches 127.4 seconds, and reuse did not visibly reduce runtime.

\paragraph{Future work.} Further work should address these limits and broaden the case studies. The mechanisation of UFO axioms~\cite{applont} could be extended by adding domain ontologies like COVER \cite{sales2018common} and extending to UFO-(A)B~\cite{ufob2013,BottiBenevidesA2019Taut}. Connecting ontology-grounded declarations and Lean proofs to quantitative model checking engines~\cite{nicoletti2026unified} would further extend \tool's capabilities.

Together with the mechanization of UFO's axiomatisation \cite{applont}, \tool{} makes UFO available both as a theory to reason about and as constraints to automatically check on DSL model instances. Its reusable certificates and source-level diagnostics thus make adopting UFO's axioms an inspectable, repeatable part of ontologically-sound model construction, with the added support of machine-checked guarantees in Lean's extensible framework.

\section*{Data Availability and Generative AI Disclosure}
\phantomsection\label{sec:code-availability}\label{sec:generative-ai-disclosure}
The \tool{} implementation, proofs, examples, and tests are available under GitHub tag \href{https://github.com/smnicoletti/lean-ufo/tree/alien-v1.0.0}{\code{alien-v1.0.0}}. For Docker images and reference measurements, see the Zenodo archive at DOI \href{https://doi.org/10.5281/zenodo.23337283}{10.5281/zenodo.23337283}. The underlying Core mechanization is archived separately~\cite{coreartifact}. OpenAI's Codex, using GPT-5 and later models, assisted with manuscript revision, software implementation and code review, and Lean proof development. The author has checked the content and remains responsible for the manuscript and artifact.

\bibliographystyle{splncs04}
\bibliography{lean-ufo-dsl}

@article{azevedo2015resources,
  author = {Azevedo, C. L. B. and Iacob, M. E. and Almeida, J. P. A. and van Sinderen, M. and Pires, L. F. and Guizzardi, G.},
  title = {{Modeling resources and capabilities in enterprise architecture: A well-founded ontology-based proposal for ArchiMate}},
  journal = {Information Systems},
  volume = {54},
  pages = {235--262},
  year = {2015},
  doi = {10.1016/j.is.2015.04.008}
}

@article{nardi2015services,
  author = {Nardi, J. C. and Falbo, R. A. and Almeida, J. P. A. and Guizzardi, G. and Pires, L. F. and van Sinderen, M. and Guarino, N. and Fonseca, C. M.},
  title = {A commitment-based reference ontology for services},
  journal = {Information Systems},
  volume = {54},
  pages = {263--288},
  year = {2015},
  doi = {10.1016/j.is.2015.01.012}
}

@inproceedings{sales2018common,
  author = {Sales, T. P. and Bai{\~a}o, F. and Guizzardi, G. and Almeida, J. P. A. and Guarino, N. and Mylopoulos, J.},
  title = {{The Common Ontology of Value and Risk}},
  booktitle = {ER},
  series = {LNCS},
  volume = {11157},
  pages = {121--135},
  publisher = {Springer},
  year = {2018},
  doi = {10.1007/978-3-030-00847-5_11}
}

@misc{twente2024nasa,
  author = {{University of Twente}},
  title = {{The World of Ontology}},
  year = {2024},
  month = {29 February},
  url = {https://www.utwente.nl/en/eemcs/news/2024/2/1380744/the-world-of-ontology}
}

@misc{iso2026ufo,
  author = {{ISO/IEC}},
  title = {{Information technology---Top level ontologies (TLO)---Part 5: Unified Foundational Ontology (UFO)}},
  howpublished = {ISO/IEC DIS 21838-5, Draft International Standard},
  year = {2026},
  note = {Under development; status checked 12 October 2026},
  url = {https://www.iso.org/standard/89915.html}
}

@misc{gufo2026,
  author = {Almeida, J. P. A. and Guizzardi, G. and Sales, T. P. and Fonseca, C. M.},
  title = {{gUFO: A Gentle Foundational Ontology for Semantic Web Knowledge Graphs}},
  howpublished = {arXiv:2603.20948},
  year = {2026},
  url = {https://arxiv.org/abs/2603.20948}
}

@article{braga2010,
  author = {Braga, B. F. B. and Almeida, J. P. A. and Guizzardi, G. and Benevides, A. B.},
  title = {{Transforming OntoUML into Alloy: Towards Conceptual Model Validation Using a Lightweight Formal Method}},
  journal = {Innovations in Systems and Software Engineering},
  volume = {6},
  pages = {55--63},
  year = {2010},
  doi = {10.1007/s11334-009-0120-5}
}

@book{jackson2012,
  author = {Jackson, D.},
  title = {{Software Abstractions: Logic, Language, and Analysis}},
  edition = {Revised},
  publisher = {MIT Press},
  year = {2012},
  url = {https://mitpress.mit.edu/9780262017152/software-abstractions/}
}

@inproceedings{ufob2013,
  author = {Guizzardi, G. and Wagner, G. and Falbo, R. A. and Guizzardi, R. S. S. and Almeida, J. P. A.},
  title = {{Towards Ontological Foundations for the Conceptual Modeling of Events}},
  booktitle = {ER},
  series = {LNCS},
  volume = {8217},
  pages = {327--341},
  publisher = {Springer},
  year = {2013},
  doi = {10.1007/978-3-642-41924-9_27}
}

@inproceedings{BottiBenevidesA2019Taut,
  author = {Botti Benevides, Alessander and Almeida, Jo{\~a}o Paulo A. and Guizzardi, Giancarlo},
  title = {{Towards a Unified Theory of Endurants and Perdurants: UFO-AB}},
  booktitle = {Proceedings of the Joint Ontology Workshops 2019. Episode V: The Styrian Autumn of Ontology},
  series = {CEUR Workshop Proceedings},
  volume = {2518},
  publisher = {CEUR-WS},
  year = {2019},
  url = {https://ceur-ws.org/Vol-2518/paper-FOUST4.pdf}
}

@article{sroiq2019,
  author = {Botti Benevides, A. and Bourguet, J. R. and Guizzardi, G. and Pe{\~n}aloza, R. and Almeida, J. P. A.},
  title = {{Representing a reference foundational ontology of events in SROIQ}},
  journal = {Applied Ontology},
  volume = {14},
  number = {3},
  pages = {293--334},
  year = {2019},
  doi = {10.3233/AO-190214}
}

@inproceedings{lean4,
  author = {de Moura, L. and Ullrich, S.},
  title = {{The Lean 4 Theorem Prover and Programming Language}},
  booktitle = {CADE 28},
  series = {LNCS},
  volume = {12699},
  pages = {625--635},
  publisher = {Springer},
  year = {2021},
  doi = {10.1007/978-3-030-79876-5_37}
}

@inproceedings{smtcoq,
  author = {Ekici, B. and Mebsout, A. and Tinelli, C. and Keller, C. and Katz, G. and Reynolds, A. and Barrett, C.},
  title = {{SMTCoq: A Plug-In for Integrating SMT Solvers into Coq}},
  booktitle = {CAV},
  series = {LNCS},
  volume = {10427},
  pages = {126--133},
  publisher = {Springer},
  year = {2017},
  doi = {10.1007/978-3-319-63390-9_7}
}

@article{ufo2022,
  author = {Guizzardi, G. and Botti Benevides, A. and Fonseca, C. M. and Porello, D. and Almeida, J. P. A. and Sales, T. P.},
  title = {{UFO: Unified foundational ontology}},
  journal = {Applied Ontology},
  volume = {17},
  number = {1},
  pages = {167--210},
  year = {2022},
  doi = {10.3233/AO-210256}
}

@inproceedings{isarare,
  author = {Lachnitt, H. and Fleury, M. and Aniva, L. and Reynolds, A. and Barbosa, H. and N{\"o}tzli, A. and Barrett, C. and Tinelli, C.},
  title = {{IsaRare: Automatic Verification of SMT Rewrites in Isabelle/HOL}},
  booktitle = {TACAS},
  series = {LNCS},
  volume = {14570},
  pages = {311--330},
  publisher = {Springer},
  year = {2024},
  doi = {10.1007/978-3-031-57246-3_17}
}

@article{warshall1962,
  author = {Warshall, S.},
  title = {{A Theorem on Boolean Matrices}},
  journal = {Journal of the ACM},
  volume = {9},
  number = {1},
  pages = {11--12},
  year = {1962},
  doi = {10.1145/321105.321107}
}

@incollection{kolaitisvardi2007,
  author = {Kolaitis, P. G. and Vardi, M. Y.},
  title = {{A Logical Approach to Constraint Satisfaction}},
  booktitle = {Finite Model Theory and Its Applications},
  pages = {339--370},
  publisher = {Springer},
  year = {2007},
  doi = {10.1007/3-540-68804-8_6},
  url = {https://www.cs.rice.edu/~vardi/papers/ircsmv7.pdf}
}

@article{ladner1977,
  author = {Ladner, R. E.},
  title = {{The Computational Complexity of Provability in Systems of Modal Propositional Logic}},
  journal = {SIAM Journal on Computing},
  volume = {6},
  number = {3},
  pages = {467--480},
  year = {1977},
  doi = {10.1137/0206033}
}

@article{kripke1962,
  author = {Kripke, S. A.},
  title = {{The Undecidability of Monadic Modal Quantification Theory}},
  journal = {Zeitschrift f{\"u}r mathematische Logik und Grundlagen der Mathematik},
  volume = {8},
  number = {2},
  pages = {113--116},
  year = {1962},
  doi = {10.1002/malq.19620080204}
}

@inproceedings{tonto2024,
  author = {Coutinho, M. L. and Almeida, J. P. A. and Sales, T. P. and Guizzardi, G.},
  title = {{A Textual Syntax and Toolset for Well-Founded Ontologies}},
  booktitle = {Formal Ontology in Information Systems},
  series = {Frontiers in Artificial Intelligence and Applications},
  volume = {394},
  pages = {208--222},
  publisher = {IOS Press},
  year = {2024},
  doi = {10.3233/FAIA241308}
}

@inproceedings{nicola2021,
  author = {Nicola, J. R. M. and Guizzardi, G.},
  title = {{On the Role of Automated Proof-Assistants in the Formalization of Upper Ontologies}},
  booktitle = {JOWO, FOUST},
  series = {CEUR Workshop Proceedings},
  volume = {2969},
  year = {2021},
  url = {https://ceur-ws.org/Vol-2969/paper55-FOUST.pdf}
}

@misc{applont,
  author = {Nicoletti, S. M.},
  title = {{A Lean Mechanization of the Unified Foundational Ontology}},
  howpublished = {Preprint},
  year = {2026},
  doi = {10.13140/RG.2.2.33424.98562}
}

@inproceedings{nicoletti2026unified,
  author = {Nicoletti, Stefano M.},
  title = {{A Unified Architecture for Risk Reasoning: Bridging Ontologies, Theorem Proving, and Model Checking}},
  booktitle = {Computer Safety, Reliability, and Security. {SAFECOMP} 2026 Workshops},
  series = {Lecture Notes in Computer Science},
  volume = {16869},
  pages = {654--661},
  year = {2027},
  publisher = {Springer},
  doi = {10.1007/978-3-032-35506-5_47}
}

@misc{coreartifact,
  author = {Nicoletti, S. M.},
  title = {{Artifact for the paper A Lean Mechanization of the Unified Foundational Ontology}},
  howpublished = {Zenodo},
  note = {Version 1.0.0},
  year = {2026},
  doi = {10.5281/zenodo.22961487}
}

@article{niu2022,
  author = {Niu, Y. and Sterling, J. and Grodin, H. and Harper, R.},
  title = {{A Cost-Aware Logical Framework}},
  journal = {Proceedings of the ACM on Programming Languages},
  volume = {6},
  number = {POPL},
  note = {Article 9},
  pages = {1--31},
  year = {2022},
  doi = {10.1145/3498670}
}

@book{owlprimer,
  editor = {Hitzler, P. and Kr{\"o}tzsch, M. and Parsia, B. and Patel-Schneider, P. F. and Rudolph, S.},
  title = {{OWL 2 Web Ontology Language Primer (Second Edition)}},
  publisher = {W3C},
  note = {{W3C} Recommendation},
  year = {2012},
  url = {https://www.w3.org/TR/owl2-primer/}
}

@book{shacl,
  editor = {Knublauch, H. and Kontokostas, D.},
  title = {{Shapes Constraint Language (SHACL)}},
  publisher = {W3C},
  note = {{W3C} Recommendation},
  year = {2017},
  url = {https://www.w3.org/TR/shacl/}
}

\clearpage
\appendix
\renewcommand{\theHsection}{appendix.\Alph{section}}
\section{Cost Proof Details}\label[appendix]{app:cost-details}
The bounds in \Cref{sec:cost} account for work performed on a compiled model, so their derivation must connect the source declarations, the stored representation, and the calls made during certification. We first explain the representation and its construction, then bound one checker call and the number of such calls in the workflow. Composing a quadratic representation-size bound with the degree-eight checker bound gives the degree-sixteen workflow bound. A final result accounts separately for diagnostic formulas. All counts use the unit-cost model of \Cref{sec:cost}, Lean's proof-processing time remains outside them.

\subsection{Representing relations and inherence paths}\label[appendix]{app:representation}
Dense tables make relation queries direct, but constructing those tables has a cost even when the declaration supplies few facts. The bounds include this initialization and the precomputation of inherence reachability, which avoids repeated path searches during checking. Here $T$ is again the number of entities and $W$ the number of worlds.

\paragraph{Relation storage and source-name indexing.}
Each relation has an internal identifier that determines whether it takes one, two, or three entity arguments. For a fixed vocabulary with $u$, $b$, and $r$ unary, binary, and ternary fields, the dense relation tables contain $uTW+bT^2W+rT^3W$ Boolean cells. Product witnesses additionally use projections, which select a coordinate of a tuple-like entity. A projection lookup uses the tuple's entity index, the position of the desired coordinate, and the world. Repeating a projection fact leaves the interpretation unchanged, and two different values for the same coordinate are rejected. To translate declared names into indices, compilation builds and reuses a separate hash map. The cost model charges each query or insertion as one abstract operation, without a constant-time claim for hashing or character-level string processing. Once names have been resolved, model queries use the indexed tables of \Cref{sec:compilation}.

\paragraph{Stored inherence reachability.}
The closure table lets the checker answer path queries without following inherence links afresh each time. At a fixed world, let $I(i,j)$ record direct inherence from entity $i$ to entity $j$, with entity indices $0,\ldots,T-1$. Warshall's algorithm builds a sequence of tables. In the increasing-index presentation below, $R_k(i,j)$ records whether a path connects $i$ to $j$ using only entities $0,\ldots,k-1$ as intermediate points:
\begin{align*}
  R_0(i,j)     & =(i=j)\lor I(i,j), \\
  R_{k+1}(i,j) & =R_k(i,j)\lor
  \bigl(R_k(i,k)\land R_k(k,j)\bigr).
\end{align*}
The initial table $R_0$ contains direct links and the zero-link path from each entity to itself. Each update keeps known paths and adds those obtained by joining a path from $i$ to $k$ with one from $k$ to $j$. For example, links from $m$ to $q$ and from $q$ to $b$ make the entry for $(m,b)$ true when $q$ is considered. After all $T$ intermediate entities have been considered, $R_T$ records every reachable pair.

In \leanfile{LeanUfo/UFO/DSL/Complexity/Closure.lean}{\path{Complexity/Closure.lean}}, \leandecl{LeanUfo/UFO/DSL/Complexity/Closure.lean}{\code{warshallStateEvalCosted}}{423} considers intermediate entities in descending order, $T-1,\ldots,0$, matching the recursive specification. Each round builds a new matrix from the previous one and visits all $T^2$ cells. Reversing the order changes which entities have been considered at an intermediate round, but the final table still records all reachable pairs. The selected evidence path can differ. To reconstruct such paths, the implementation also stores next-hop indices: an existing entry keeps its previous choice, while a newly discovered path takes its first hop from the route towards the intermediate entity. Repeating the construction for all $W$ worlds gives the $W(23T^3+48T^2+5T+3)$ bound in \Cref{tab:bounds}. The table includes zero-link paths, whereas \(\ufopred{MomentOf}\) requires at least one inherence link. Its correspondence theorem therefore assumes distinct endpoints. Ultimate-bearer queries satisfy this premise because their starting entity is a \ufocat{Moment} and their endpoint is not (\Cref{sec:inherence-closure}).

\subsection{Bounding one checker call}\label[appendix]{app:checker-cost}
A checker combines relation queries through Boolean operations and finite quantifiers. Their compositional bounds give a cost in terms of the compiled model's size, while a separate size theorem then expresses that cost in terms of the source declaration. This gives a common upper bound for one checker call. The workflow proof combines it with a bound on the number of calls made during certification.

\paragraph{Composing quantifier costs.}
If a predicate costs at most $K$ per element, a counted universal traversal of $m$ elements costs at most $m(K+2)$: each visit adds the predicate cost, one iteration charge, and one Boolean test. Substituting inner bounds into outer traversals bounds nested quantifiers; adding the per-axiom bounds then bounds the registry. A failed universal test can stop the traversal early, while the upper bound allows for visiting every element.

\paragraph{From source size to one checker call.}
Let $C$ be the child's source metric, $P$ the parent's metric, and $N=\max(C,P)$. For a root model, take $P=C$. These metrics measure the structured input and the storage it requires: the source metric includes relation-table cells, expanded facts, and stored witness entries as well as the declarations. It accounts for specialization expansion and the largest number of tuple coordinates addressed by a projection or product family. The compiled checker metric $n$ counts worlds, things, relation cells, product-family records and their arrays of dimensions and associated types, and stored reachability tables. Each metric includes an added 1, ensuring $C,P,N\ge1$.

The correctness results in \leanfile{LeanUfo/UFO/DSL/Compiler/VerifiedModel.lean}{\path{Compiler/VerifiedModel.lean}} ensure that sparse and dense lookups return the same facts, and that stored reachability agrees with paths of zero or more direct inherence links. The cost calculation uses a separate result: successful compilation produces a model whose size metric $n$ is at most $3C^2$, where $C$ is the source metric defined above. Each registered checker already has a proved upper bound of $8367n^8$ counted operations. Substituting the upper bound for $n$ expresses this checking cost entirely in terms of $C$:
\[
  \cost(\text{check})\le8367n^8
  \le8367(3C^2)^8=54\,895\,887C^{16}.
\]
The exponent 16 therefore comes from composing the quadratic size bound with the degree-eight checking bound. To include construction of the finite model supplied to the checker, we add its cost bound $537C^4$ to the checker-only bound above. Since $C\ge1$, we have $C^4\le C^{16}$, allowing us to combine the two costs into a single term:
\begin{align*}
  \cost(\text{build and check})
   & \le 54\,895\,887C^{16}+537C^4 \\
   & \le (54\,895\,887+537)C^{16}  \\
   & =54\,896\,424C^{16}=B(C).
\end{align*}
This combined bound is proved by \leandecl{LeanUfo/UFO/DSL/Complexity/Theorems.lean}{\path{reconstructedCheck_source_bound}}{1004} in \leanfile{LeanUfo/UFO/DSL/Complexity/Theorems.lean}{\path{Complexity/Theorems.lean}}. Model construction retains its degree-four bound; the degree-sixteen expression is a convenient upper bound for the combined work.
Charging $B(C)$ for every call therefore also covers repeated reconstruction of the model. This is thus a conservative bound, not a claim that each call incurs that much work.

\subsection{From checker calls to certification}\label[appendix]{app:workflow-cost}
Certification can try reuse, fall back to fresh checking, and attempt to confirm a counterexample after a failure. To bound this control flow, the proof limits how many checker calls each branch can make and charges the per-call allowance just derived. It also counts the surrounding compilation and driver operations.

\paragraph{What qualifies as a registered call.}
The per-call allowance applies only to computations whose counted work is covered by a registry theorem. The interface \leandecl{LeanUfo/UFO/DSL/Complexity/Certification.lean}{\code{CompiledInput.Registered}}{46} in \leanfile{LeanUfo/UFO/DSL/Complexity/Certification.lean}{\path{Complexity/Certification.lean}} expresses this requirement: on the reconstructed model, each supplied checker must return the same \emph{Boolean answer and operation count} as a bounded registry entry. Merely returning the same answer would permit an arbitrarily expensive implementation. The requirement covers child checks, parent checks used in reuse, and checker calls made while attempting semantic proofs or confirming counterexamples. A \leandecl{LeanUfo/UFO/DSL/Complexity/Certification.lean}{\code{CompiledInput}}{30} also contains evidence of successful compilation and nonempty entity and world domains. The workflow receives proof-attempt outcomes as inputs and counts decisions such as retrying or reporting failure; Lean's work in producing those outcomes is excluded.

\paragraph{From calls to the workflow.}
For each axiom, the bound allows up to six model-reconstruction and checker calls while proving a successful Boolean result, including reuse and fallback attempts, and two more while constructing its semantic proof. It separately counts selection of reuse candidates, preliminary checks, and the driver's decisions. After a failure, the driver in \leanfile{LeanUfo/UFO/DSL/Certificate/Checking.lean}{\path{Certificate/Checking.lean}} still visits the remaining registry entries without attempting their proofs; the bound includes the loop, array-read, and failure-test overhead of these skipped entries. The theorem \leandecl{LeanUfo/UFO/DSL/Complexity/Certification.lean}{\code{sourceWorkflow\_bound}}{547} gives the following common upper bound, where $R$ is the number of scheduled axiom checks and $D$ bounds the work of producing the selected diagnostic report:
\begin{align*}
  \cost(\text{workflow})\le{} & 6129C^5+5                                \\
                              & +R\bigl(124C^4+18C+11023P+8B(N)+62\bigr) \\
                              & +2B(C)+9+D.
\end{align*}
The term $2B(C)$ allows two further model-reconstruction and checker calls when attempting to confirm a counterexample after failure. On a successful registry run that attempt and its report are absent; the displayed inequality allows for them to give a common bound. Replacing $C$ and $P$ by $N$ and absorbing lower powers into $N^{16}$ yields
\[
  \cost(\text{workflow})\le
  (439\,182\,619R+109\,798\,991)N^{16}+D.
\]
Corresponding results are \leandecl{LeanUfo/UFO/DSL/Complexity/Certification.lean}{\path{sourceWorkflow_scalar_bound}}{615} and, with $R=113$, \leandecl{LeanUfo/UFO/DSL/Complexity/Certification.lean}{\path{sourceWorkflow_fixed_data_bound}}{656}. The latter yields the coefficient $49\,737\,434\,938$ in \Cref{tab:bounds}. Thus the bound grows linearly with the number of scheduled checks when the model-size and diagnostic costs are fixed. This dependence on $R$ permits more calls to bounded registry checks, not arbitrary new formulas: each call must still satisfy the registration requirement above.

The theorem \leandecl{LeanUfo/UFO/DSL/Complexity/Certification.lean}{\code{sourceWorkflowScalarBound\_mono}}{683} proves that the upper bound is nondecreasing in $N$, $R$, and $D$. Actual execution can become cheaper when an added fact supplies an earlier witness. A failed derived assertion stops execution before the registry; its report is covered by the preliminary $6129C^5$ term. Diagnostic evaluation and reporting require their own bounds, described next.

\subsection{Accounting for diagnostic formulas}\label[appendix]{app:diagnostic-cost}
A failed check can trigger a search for an assignment explaining the failure. The work depends on the formula being explained: each nested quantifier can require another traversal of the model. Keeping this dependence explicit explains why a fixed formula admits a polynomial bound while unrestricted formula input does not receive the same guarantee.

Let $s$ count the formula's atoms, connectives, and quantifiers; let $q$ be its maximum nesting depth of object and world quantifiers; and let $e$ count variables already assigned an entity or world before evaluation. Modal operators count as world quantifiers. During evaluation, at most $E=e+q$ bindings are needed. If $A$ bounds the cost of evaluating one atomic formula with up to $E$ assigned variables, then
\begin{equation}\label{eq:formula}
  \cost(\varphi)\le s(A+8E+4)(W+T+1)^q.
\end{equation}
The proof in \leanfile{LeanUfo/UFO/DSL/Complexity/Diagnostics/Formula.lean}{\path{Complexity/Diagnostics/Formula.lean}} follows the formula structure: a connective combines its children's bounds, while a quantifier can evaluate its body once per domain element. This gives the factor $(W+T+1)^q$. Fixing the formula fixes $q$ and gives a polynomial in the model parameters under the stated atomic-cost bound. When the formula is part of the input, $q$ can grow too, so the expression has no fixed polynomial degree in the combined input size. Turning evaluation results into a readable report adds work depending on formula size, assignment size, and emitted rows. The workflow's allowance $D$ accounts for the selected diagnostic, including its reporting budget. That budget limits the evidence retained; it does not necessarily limit all work done to find it (\Cref{app:evaluation}).

\section{Extended Evaluation}\label[appendix]{app:evaluation}
The evaluation asks whether the language represents the intended scenarios, whether the implementation produces the expected certificates and diagnostics, and how long the tested computations take. This appendix gives the methods and evidence behind the summary in \Cref{sec:evaluation}. It separates scenario coverage from regression checks and distinguishes complete certification timings from measurements of individual algorithms. The final tables report every executable example and generated workload, using ten measured repetitions after one preliminary run excluded from the summaries (the \textit{warm-up}).

\subsection{Measurements and reproduction}\label[appendix]{app:protocol}
The experiment runner checks outcomes as well as times: a fast run is not accepted if it omits a model or produces the wrong result. \leanfile{LeanUfo/PerformanceExperiments.lean}{\path{LeanUfo/PerformanceExperiments.lean}} runs the model examples and generated workloads through the single flag in \Cref{sec:evaluation}. It registers every file in \path{ConcreteExamples/}, checks the expected model names and outcomes, and rejects missing observations, changed synthetic operation counts, and process timeouts. Concept evolution is recorded as unsupported.

\paragraph{What the timers include.}
The per-model timer in \leanfile{LeanUfo/UFO/DSL/Syntax.lean}{\path{Syntax.lean}} begins with compilation of the structured declaration and ends after certificate or diagnostic data generation. It includes generated declarations, native evaluation, and proof processing, but excludes surface parsing, merging inherited declarations, later \code{export\_certificate} commands, and interactive React rendering. Whole-file timings additionally include process startup, imports, parsing, and all declarations in the file. These two measurements answer different questions: how long \tool{} takes to process a declaration after parsing, and how long Lean takes to process its containing file.

\paragraph{Repeated runs.}
On the machine specified in \Cref{sec:evaluation}, each example file runs in a fresh process with prebuilt dependencies. Files are processed sequentially, their order rotates between repetitions, and declaration order within each file is unchanged. The preliminary run executes all experiments to reduce first-use effects; its observations are retained but excluded from statistics. The OS file cache is not flushed, and idle sleep is inhibited during measurement. The reported experiments used a 600-second limit per example or synthetic invocation, with any timeout invalidating the run. The artifact defaults to 3600 seconds to accommodate slower machines; reviewers can change this limit, which is recorded in the experiment metadata. Parent, reuse-enabled child, and fresh-child timings describe declarations in their existing source order. They allow the reported comparison, but are not a controlled experiment isolating the effect of reuse alone.

\paragraph{Saved evidence and generated tables.}
Each invocation creates a visible \path{experiments/} subdirectory containing raw observations, process logs, summary statistics, machine information, and hashes of the measured Lean sources. Only a completed invocation with \code{valid=true} in \path{result.json} supplies reported measurements; earlier interrupted invocations are excluded. The results archive includes the measured source files, raw observations, and execution metadata. The summaries give the mean, sample standard deviation, median, and range over measured repetitions. A single measured repetition has no standard-deviation estimate.

The completed run passed its outcome and source-stability checks, and an independent recomputation reproduced all 172 statistical summaries from the raw observations. The command \code{UFO\_GENERATE\_TABLES=1 lake test} validates a saved run and generates a standalone PDF and the LaTeX table fragments used in this paper. It recomputes statistics from the raw observations and checks agreement with the saved logs before rendering.

\subsection{What the example models represent}\label[appendix]{app:scenario-coverage}
The source-inspired examples test whether selected UFO scenarios can be expressed and certified. Their certificates apply to the declared interpretations, so understanding the omitted context is important when relating them to the original examples in Guizzardi et al.~\cite{ufo2022}.

\paragraph{Adaptation to the source scenarios.}
The table case represents one component rather than the source's complete five-component table and replacement sequence. The school case retains the alternating teacher \ufocat{Roles} but omits the school, courses, classes, and employment and enrolment relationships. The flower uses two colour values and omits the full \ufocat{Type} and colour hierarchy. The walk omits intentions, destinations, arrival, and the full classification hierarchy. The descriptions below explain the structures retained in these interpretations. These example files are in \path{ConcreteExamples/}.

\paragraph{Example encodings.}
\leanfile{LeanUfo/UFO/DSL/ConcreteExamples/WoodenTable.lean}{\code{WoodenTable.lean}} describes \emph{constitution}: material makes up an \ufocat{Object}, while the two remain distinct. It contains a wood-portion \ufocat{Kind}, a table-component \ufocat{Kind}, and one \ufocat{Individual} of each. The wood exists in three worlds named for raw wood, assembly, and demolition. The component exists only in the assembled world, where the declaration asserts \(\ufopred{Constitution}\). The tool checks this relation from its definition. As before, world names impose no temporal order.

\leanfile{LeanUfo/UFO/DSL/ConcreteExamples/FlowerPropertyChange.lean}{\code{FlowerPropertyChange.lean}} returns to the distinction between a \ufocat{Quality} and its value. Among its ten things, \code{Color1} is the colour \ufocat{Quality} of the flower \code{Rose1}. It has value Red in summer and Brown in autumn. Each value is a \ufocat{Quale}, organized within a \ufocat{Quality Dimension}. Here that dimension has two values and a discrete distance table satisfying the finite distance obligations. Distance numbers are represented by abstract entities and relation facts.

\leanfile{LeanUfo/UFO/DSL/ConcreteExamples/RedirectedWalk.lean}{\code{RedirectedWalk.lean}} uses six things and two worlds. Following the source, it represents \code{PaulsWalk} as a \ufocat{Mode}, a dependent \ufocat{Individual} inhering in Paul. A \ufocat{Phase} classifies an entity contingently according to its own condition, as ongoing and redirected do here. The declaration asserts that these \ufocat{Phases} partition the walk \ufocat{Kind} at each world. Certification checks the change together with coverage and disjointness.

Concept evolution identifies a limit of the current language. The source's marriage example involves higher-order classification, where \ufocat{Types} themselves have \ufocat{Types}. Although the core contains the relevant categorization axiom (a108), the current surface language and finite representation do not faithfully distinguish the required levels. The repository documents the intended pattern without issuing a certificate for it.

\paragraph{Other exercised features.}
Further examples exercise model extension and more involved dependencies. A three-world model contains a \ufocat{Relator}, an entity that connects participants through their dependent properties, as a marriage connects its spouses. It combines inherence, parthood, a founding occurrence, and \emph{mediation}, the relation linking a \ufocat{Relator} to its participants. Other examples demonstrate product-family and projection syntax, although their colour-space names are not classified as active \ufocat{Quality Domains}. The substantive witness conditions of (a99) are exercised by dedicated checker tests. The example models certify without changes to resource limits.

\subsection{Measuring selected algorithms as inputs grow}\label[appendix]{app:workloads}
The generated workloads isolate operations that a complete model check might skip after an earlier failure. Each input pattern exercises a particular operation, such as scanning a dense relation or rebuilding inherence reachability. This makes it possible to measure that operation even though the generated facts do not form a valid UFO model. Here a \emph{family} means one input pattern repeated at different entity counts, as specified in \Cref{tab:probe-details}.

\paragraph{Inputs and timed stages.}
The experiment runner invokes \leanfile{LeanUfo/ComplexityBenchmarks.lean}{\path{LeanUfo/ComplexityBenchmarks.lean}} with \code{--extended}, selecting one world and $T\in\{2,3,5,9,17,33\}$ for each family. Without \code{--extended}, the standalone benchmark uses the four smaller sizes. Both configurations record operation counts and elapsed times for compilation into relation tables and reachability, assembly of the finite-model representation, aggregate axiom checking, and the family's targeted operation. All generated inputs omit facts required by the axioms, so aggregate rejection is expected. The targeted operation runs independently and must produce its specified result. Consequently, aggregate-checking timings measure early rejection, while targeted timings measure the selected work; neither is a certification time for a valid UFO model.

\paragraph{Timing boundaries.}
Each stage must finish computing its result before the benchmark records its end time; otherwise, that work could be deferred and mistakenly counted as part of the next stage. The benchmark enforces this by storing the result in a temporary memory cell and reading it back through a separate function. The measured time includes these extra memory operations, cost instrumentation, and result validation. The timestamps use nanoseconds, but this resolution does not imply nanosecond measurement accuracy. Very short timings must therefore be interpreted with caution.

\begin{table}[htbp]
  \caption{Inputs and measured probes for the generated scaling experiment.}
  \label{tab:probe-details}
  \begin{tabularx}{\textwidth}{@{}>{\raggedright\arraybackslash}p{.19\textwidth}YY@{}}
    \toprule Family & Generated input                                                       & Measured probe                                                                                                                               \\\midrule
    Sparse          & $T$ \ufocat{Endurant} facts.                                          & Universal scan of those unary cells.                                                                                                         \\
    Dense           & Every ordered pair is a parthood fact.                                & Nested universal scan of all $T^2$ cells.                                                                                                    \\
    Cyclic          & Inherence edges $i\to(i+1)\bmod T$.                                   & Rebuild closure; validate that all pairs are reachable.                                                                                      \\
    Product         & $T$ families, each with $T$ dimensions and $T$ \ufocat{Type} entries. & Scan to the final family matching the requested domain and type; reject it because a required association is missing.                        \\
    Projection      & Coordinate $(i,j)$ maps to $(i+j)\bmod T$.                            & Scan all $T^2$ coordinates, including three counted operations per cell to compute the expected value and compare it with the lookup result. \\
    \bottomrule
  \end{tabularx}
\end{table}

\paragraph{Checking that the intended work occurred.}
Each targeted operation has an expected result, so a run that skips or miscomputes the intended work is rejected. For each coordinate $(i,j)$, the projection probe reads the stored value, computes the expected value $(i+j)\bmod T$, and checks that they agree. Its operation count includes both reading the table and checking the answer. The cyclic probe validates that every pair is reachable after rebuilding closure: this validation is timed, but its operation count covers only the rebuild. The product probe must reach and reject the final matching candidate; separate checker tests cover successful product validation.

The benchmark driver also checks that counts do not decrease along selected growing inputs, to catch changes in cost accounting. These checks vary worlds, entities, facts, or witness slots for compilation, and input size for each targeted operation. They are regressions for those input sequences. The general upper bounds come from the proofs in \Cref{sec:cost}, and do not require actual costs to increase after every possible model change.

\subsection{What the regression tests establish}\label[appendix]{app:regressions}
The regression suite in \path{LeanUfo/Test/} complements the proofs by exercising the user-facing workflow and checking expected behaviour on concrete inputs. It tests certification and rejection, changes to inherited models, exported certificate metadata, and the explanations presented after failure. Agreement tests then compare the independent diagnostic and checker implementations.

\paragraph{Certification and extension regressions.}
Positive DSL examples must expose generated per-axiom proofs. Negative examples must fail at the intended axiom and produce a confirmed semantic counterexample; an earlier rejection or unsuccessful proof attempt does not count. The coverage registry distinguishes dedicated examples, obligations enforced by construction, and axioms without a dedicated negative example.

Extension tests check that reuse responds to changes in the model. \leanfile{LeanUfo/Test/Certification/Positive/ModelExtension.lean}{\path{LeanUfo/Test/Certification/Positive/ModelExtension.lean}} exercises reuse and recomputation of affected parthood obligations for a renamed parent, a fresh-check variant, and a car extended with a window. Other examples check imported parents and rejection of invalid child additions. Export tests check that certificate metadata can be revalidated against Lean declarations and that incomplete or altered metadata is rejected. Cases include missing, duplicate, malformed, and altered manifest rows, together with exporting concrete manifests and revalidating one against its Lean module.

\paragraph{Diagnostic evaluation and names.}
These tests check that an explanation identifies the intended entities and evaluates their relations, instead of relying on names or assertion text. Axiom-specific searches must recover expected witnesses, and rendering tests cover namespace-qualified and escaped names. When nested quantifiers reuse a variable name, evaluation must use the innermost assignment; an unassigned variable must remain symbolic and not appear as a concrete entity or world. Derived-predicate tests check the compiled interpretation: disjointness, for example, requires both arguments to be \ufocat{Types} and to have no shared instances. A separate test checks that recording an assertion as text does not make it evaluate to true. These checks support the explanations in \Cref{sec:diagnostics}.

\paragraph{Agreement between diagnostics and checkers.}
An explanation would be misleading if its diagnostic formula tested a different condition from the checker that rejected the model. \leanfile{LeanUfo/Test/Diagnostics/FormulaAgreement.lean}{\path{LeanUfo/Test/Diagnostics/FormulaAgreement.lean}} guards against this by evaluating both implementations on the same generated fact tables and comparing their Boolean answers. These tests ask whether two implementations agree; the handwritten DSL examples instead ask whether the tool produces a specified expected outcome.

Seeds 0--199 reproducibly generate 200 combinations of primitive facts over two entities and two worlds. Each input is checked against all 104 registered generic diagnostic formulas and their corresponding checkers, giving 20,800 comparisons, all of which passed. The tables need not satisfy UFO's axioms, and each comparison runs independently, including checks that aggregate evaluation would skip after an earlier failure.

\paragraph{Evidence budgets.}
The diagnostic pane limits how much evidence it presents so that a failure report remains inspectable. By default, it retains at most 128 evidence items, such as assignments and supporting facts, in a fixed order. The general formula-based search stops at this limit; some axiom-specific routines construct their evidence first and then truncate the report. The display limit therefore does not necessarily bound the work needed to find the evidence. \Cref{sec:cost} accounts separately for evaluation, search, and rendering.

\subsection{Complete measurements}\label[appendix]{app:measurements}
The tables below showcase the individual measurements behind the main-body summaries. They separate the cost of processing a declaration from the cost of its containing file, then report operation counts and stage timings for every generated input. All times are means with sample standard deviations over ten measured repetitions.

\paragraph{Model and file timings.}
\Cref{tab:all-model-times} reports each declaration's compilation-to-result time; \Cref{tab:file-times} adds process startup, imports, parsing, and the remaining work in its file. Declaration names appear beneath their file names in source order. Mode B marks a base declaration, R enables reuse, and F forces fresh checking. Enabling reuse does not imply that every axiom proof is reused. Outcome C means certification; R10, R13, R18, and R61 mean confirmed violations of (a10), (a13), (a18), and (a61), respectively. Every repetition produced the listed outcome.

\begingroup
\small
\setlength{\tabcolsep}{4pt}
\begin{longtable}{@{}>{\raggedright\leftskip=1em\arraybackslash}p{.47\textwidth}rrccr@{}}
\caption{All executable model declarations: worlds $W$, things $T$, checking mode, outcome, and time in seconds (mean $\pm$ SD). Files are relative to \texttt{ConcreteExamples/}.}\label{tab:all-model-times}\\
\toprule \multicolumn{1}{@{}l}{Declaration} & $W$ & $T$ & Mode & Outcome & Time (s) \\\midrule
\endfirsthead
\multicolumn{6}{l}{\tablename~\thetable\ (continued)}\\
\toprule \multicolumn{1}{@{}l}{Declaration} & $W$ & $T$ & Mode & Outcome & Time (s) \\\midrule
\endhead
\midrule\multicolumn{6}{r}{Continued on next page}\\
\endfoot
\bottomrule
\endlastfoot
\multicolumn{6}{@{}l}{\leanfile{LeanUfo/UFO/DSL/ConcreteExamples/Minimal.lean}{\path{Minimal.lean}}}\\*
\code{Minimal\allowbreak Command} & 1 & 2 & B & C & $0.515 \pm 0.024$ \\
\multicolumn{6}{@{}l}{\leanfile{LeanUfo/UFO/DSL/ConcreteExamples/Company.lean}{\path{Company.lean}}}\\*
\code{Company\allowbreak Example} & 1 & 4 & B & C & $0.746 \pm 0.023$ \\
\multicolumn{6}{@{}l}{\leanfile{LeanUfo/UFO/DSL/ConcreteExamples/Role.lean}{\path{Role.lean}}}\\*
\code{Role\allowbreak Example} & 2 & 3 & B & C & $0.753 \pm 0.053$ \\
\multicolumn{6}{@{}l}{\leanfile{LeanUfo/UFO/DSL/ConcreteExamples/WoodenTable.lean}{\path{WoodenTable.lean}}}\\*
\code{Wooden\allowbreak Table\allowbreak Example} & 3 & 4 & B & C & $1.735 \pm 0.051$ \\
\multicolumn{6}{@{}l}{\leanfile{LeanUfo/UFO/DSL/ConcreteExamples/SchoolRoles.lean}{\path{SchoolRoles.lean}}}\\*
\code{School\allowbreak Roles\allowbreak Example} & 2 & 4 & B & C & $1.045 \pm 0.034$ \\
\multicolumn{6}{@{}l}{\leanfile{LeanUfo/UFO/DSL/ConcreteExamples/FlowerPropertyChange.lean}{\path{FlowerPropertyChange.lean}}}\\*
\code{Flower\allowbreak Property\allowbreak Change\allowbreak Example} & 2 & 10 & B & C & $88.33 \pm 0.82$ \\
\multicolumn{6}{@{}l}{\leanfile{LeanUfo/UFO/DSL/ConcreteExamples/RedirectedWalk.lean}{\path{RedirectedWalk.lean}}}\\*
\code{Redirected\allowbreak Walk\allowbreak Example} & 2 & 6 & B & C & $4.64 \pm 0.10$ \\
\multicolumn{6}{@{}l}{\leanfile{LeanUfo/UFO/DSL/ConcreteExamples/UltimateBearer.lean}{\path{UltimateBearer.lean}}}\\*
\code{Ultimate\allowbreak Bearer\allowbreak Example} & 1 & 4 & B & C & $0.740 \pm 0.039$ \\
\multicolumn{6}{@{}l}{\leanfile{LeanUfo/UFO/DSL/ConcreteExamples/StudentEnrollmentMode.lean}{\path{StudentEnrollmentMode.lean}}}\\*
\code{Student\allowbreak Enrollment\allowbreak Mode\allowbreak Example} & 1 & 4 & B & C & $0.749 \pm 0.048$ \\
\multicolumn{6}{@{}l}{\leanfile{LeanUfo/UFO/DSL/ConcreteExamples/GrantGoal.lean}{\path{GrantGoal.lean}}}\\*
\code{Grant\allowbreak Goal\allowbreak Example} & 1 & 4 & B & C & $0.748 \pm 0.031$ \\
\multicolumn{6}{@{}l}{\leanfile{LeanUfo/UFO/DSL/ConcreteExamples/ColorSpaceProductFamily.lean}{\path{ColorSpaceProductFamily.lean}}}\\*
\code{Color\allowbreak Space\allowbreak Product\allowbreak Family} & 1 & 10 & B & C & $48.29 \pm 0.59$ \\
\code{Color\allowbreak Space\allowbreak Product\allowbreak Family\allowbreak Facts} & 1 & 8 & B & C & $11.19 \pm 0.18$ \\
\multicolumn{6}{@{}l}{\leanfile{LeanUfo/UFO/DSL/ConcreteExamples/ReuseModelExtension.lean}{\path{ReuseModelExtension.lean}}}\\*
\code{Car\allowbreak Base} & 1 & 2 & B & C & $0.531 \pm 0.030$ \\
\code{Car\allowbreak With\allowbreak Window} & 1 & 4 & R & C & $0.817 \pm 0.045$ \\
\code{Car\allowbreak With\allowbreak Window\allowbreak Fresh} & 1 & 4 & F & C & $0.753 \pm 0.034$ \\
\code{Car\allowbreak Base\allowbreak Alias} & 1 & 2 & R & C & $0.716 \pm 0.045$ \\
\multicolumn{6}{@{}l}{\leanfile{LeanUfo/UFO/DSL/ConcreteExamples/ReuseRoleExtension.lean}{\path{ReuseRoleExtension.lean}}}\\*
\code{Person\allowbreak Lifecycle\allowbreak Base} & 2 & 2 & B & C & $0.586 \pm 0.034$ \\
\code{Person\allowbreak With\allowbreak Employment\allowbreak Role} & 2 & 3 & R & C & $0.860 \pm 0.064$ \\
\code{Person\allowbreak With\allowbreak Employment\allowbreak Role\allowbreak Fresh} & 2 & 3 & F & C & $0.754 \pm 0.047$ \\
\multicolumn{6}{@{}l}{\leanfile{LeanUfo/UFO/DSL/ConcreteExamples/ReuseModeExtension.lean}{\path{ReuseModeExtension.lean}}}\\*
\code{Person\allowbreak Bearer\allowbreak Base} & 1 & 2 & B & C & $0.530 \pm 0.041$ \\
\code{Person\allowbreak With\allowbreak Enrollment\allowbreak Mode} & 1 & 4 & R & C & $0.788 \pm 0.037$ \\
\code{Person\allowbreak With\allowbreak Enrollment\allowbreak Mode\allowbreak Fresh} & 1 & 4 & F & C & $0.731 \pm 0.028$ \\
\multicolumn{6}{@{}l}{\leanfile{LeanUfo/UFO/DSL/ConcreteExamples/RelatorProbe.lean}{\path{RelatorProbe.lean}}}\\*
\code{Relator\allowbreak Probe} & 3 & 10 & B & C & $127.4 \pm 2.0$ \\
\multicolumn{6}{@{}l}{\leanfile{LeanUfo/UFO/DSL/ConcreteExamples/FailedConstitution.lean}{\path{FailedConstitution.lean}}}\\*
\code{Failed\allowbreak Constitution\allowbreak Example} & 2 & 4 & B & R61 & $0.566 \pm 0.025$ \\
\multicolumn{6}{@{}l}{\leanfile{LeanUfo/UFO/DSL/ConcreteExamples/FailedFlowerTaxonomy.lean}{\path{FailedFlowerTaxonomy.lean}}}\\*
\code{Failed\allowbreak Flower\allowbreak Taxonomy\allowbreak Example} & 2 & 4 & B & R18 & $0.394 \pm 0.053$ \\
\multicolumn{6}{@{}l}{\leanfile{LeanUfo/UFO/DSL/ConcreteExamples/FailedRoleTaxonomy.lean}{\path{FailedRoleTaxonomy.lean}}}\\*
\code{Failed\allowbreak Role\allowbreak Taxonomy\allowbreak Example} & 2 & 3 & B & R13 & $0.2151 \pm 0.0054$ \\
\multicolumn{6}{@{}l}{\leanfile{LeanUfo/UFO/DSL/ConcreteExamples/FailedStudentEnrollment.lean}{\path{FailedStudentEnrollment.lean}}}\\*
\code{Student\allowbreak Enrollment} & 2 & 2 & B & R10 & $0.0999 \pm 0.0054$ \\
\multicolumn{6}{@{}l}{\leanfile{LeanUfo/UFO/DSL/ConcreteExamples/FailedReuseExtension.lean}{\path{FailedReuseExtension.lean}}}\\*
\code{Valid\allowbreak Vehicle\allowbreak Base\allowbreak Example} & 1 & 2 & B & C & $0.515 \pm 0.021$ \\
\code{Invalid\allowbreak Vehicle\allowbreak Extension\allowbreak Example} & 1 & 2 & R & R13 & $0.1023 \pm 0.0027$ \\
\multicolumn{6}{@{}l}{\leanfile{LeanUfo/UFO/DSL/ConcreteExamples/FailedReuseConstitutionExtension.lean}{\path{FailedReuseConstitutionExtension.lean}}}\\*
\code{Valid\allowbreak Constitution\allowbreak Base\allowbreak Example} & 1 & 4 & B & C & $0.733 \pm 0.059$ \\
\code{Invalid\allowbreak Symmetric\allowbreak Constitution\allowbreak Extension\allowbreak Example} & 1 & 4 & R & R61 & $0.488 \pm 0.026$ \\
\end{longtable}
\endgroup

\begingroup
\small
\setlength{\tabcolsep}{4pt}
\begin{longtable}{@{}>{\raggedright\arraybackslash}p{.59\textwidth}cr@{}}
\caption{Whole-file elapsed time, including startup, imports, all declarations, and certificate-export commands where present (seconds, mean $\pm$ SD). C denotes expected process success; R denotes an expected axiom rejection. File names omit \code{.lean}.}\label{tab:file-times}\\
\toprule File & Outcome & Time (s) \\\midrule
\endfirsthead
\multicolumn{3}{l}{\tablename~\thetable\ (continued)}\\
\toprule File & Outcome & Time (s) \\\midrule
\endhead
\midrule\multicolumn{3}{r}{Continued on next page}\\
\endfoot
\bottomrule
\endlastfoot
\leanfile{LeanUfo/UFO/DSL/ConcreteExamples/Minimal.lean}{\code{Minimal}} & C & $2.280 \pm 0.080$ \\
\leanfile{LeanUfo/UFO/DSL/ConcreteExamples/Company.lean}{\code{Company}} & C & $2.544 \pm 0.072$ \\
\leanfile{LeanUfo/UFO/DSL/ConcreteExamples/Role.lean}{\code{Role}} & C & $2.53 \pm 0.11$ \\
\leanfile{LeanUfo/UFO/DSL/ConcreteExamples/WoodenTable.lean}{\code{Wooden\allowbreak Table}} & C & $3.54 \pm 0.11$ \\
\leanfile{LeanUfo/UFO/DSL/ConcreteExamples/SchoolRoles.lean}{\code{School\allowbreak Roles}} & C & $2.822 \pm 0.081$ \\
\leanfile{LeanUfo/UFO/DSL/ConcreteExamples/FlowerPropertyChange.lean}{\code{Flower\allowbreak Property\allowbreak Change}} & C & $90.12 \pm 0.86$ \\
\leanfile{LeanUfo/UFO/DSL/ConcreteExamples/RedirectedWalk.lean}{\code{Redirected\allowbreak Walk}} & C & $6.56 \pm 0.20$ \\
\leanfile{LeanUfo/UFO/DSL/ConcreteExamples/UltimateBearer.lean}{\code{Ultimate\allowbreak Bearer}} & C & $2.55 \pm 0.12$ \\
\leanfile{LeanUfo/UFO/DSL/ConcreteExamples/StudentEnrollmentMode.lean}{\code{Student\allowbreak Enrollment\allowbreak Mode}} & C & $2.57 \pm 0.13$ \\
\leanfile{LeanUfo/UFO/DSL/ConcreteExamples/GrantGoal.lean}{\code{Grant\allowbreak Goal}} & C & $2.579 \pm 0.087$ \\
\leanfile{LeanUfo/UFO/DSL/ConcreteExamples/ColorSpaceProductFamily.lean}{\code{Color\allowbreak Space\allowbreak Product\allowbreak Family}} & C & $61.34 \pm 0.78$ \\
\leanfile{LeanUfo/UFO/DSL/ConcreteExamples/ReuseModelExtension.lean}{\code{Reuse\allowbreak Model\allowbreak Extension}} & C & $4.90 \pm 0.33$ \\
\leanfile{LeanUfo/UFO/DSL/ConcreteExamples/ReuseRoleExtension.lean}{\code{Reuse\allowbreak Role\allowbreak Extension}} & C & $4.05 \pm 0.21$ \\
\leanfile{LeanUfo/UFO/DSL/ConcreteExamples/ReuseModeExtension.lean}{\code{Reuse\allowbreak Mode\allowbreak Extension}} & C & $3.91 \pm 0.23$ \\
\leanfile{LeanUfo/UFO/DSL/ConcreteExamples/RelatorProbe.lean}{\code{Relator\allowbreak Probe}} & C & $129.2 \pm 2.0$ \\
\leanfile{LeanUfo/UFO/DSL/ConcreteExamples/FailedConstitution.lean}{\code{Failed\allowbreak Constitution}} & R & $3.0 \pm 1.7$ \\
\leanfile{LeanUfo/UFO/DSL/ConcreteExamples/FailedFlowerTaxonomy.lean}{\code{Failed\allowbreak Flower\allowbreak Taxonomy}} & R & $2.04 \pm 0.20$ \\
\leanfile{LeanUfo/UFO/DSL/ConcreteExamples/FailedRoleTaxonomy.lean}{\code{Failed\allowbreak Role\allowbreak Taxonomy}} & R & $1.823 \pm 0.068$ \\
\leanfile{LeanUfo/UFO/DSL/ConcreteExamples/FailedStudentEnrollment.lean}{\code{Failed\allowbreak Student\allowbreak Enrollment}} & R & $1.714 \pm 0.092$ \\
\leanfile{LeanUfo/UFO/DSL/ConcreteExamples/FailedReuseExtension.lean}{\code{Failed\allowbreak Reuse\allowbreak Extension}} & R & $2.320 \pm 0.080$ \\
\leanfile{LeanUfo/UFO/DSL/ConcreteExamples/FailedReuseConstitutionExtension.lean}{\code{Failed\allowbreak Reuse\allowbreak Constitution\allowbreak Extension}} & R & $2.89 \pm 0.15$ \\
\leanfile{LeanUfo/UFO/DSL/ConcreteExamples/ConceptEvolution.lean}{\code{ConceptEvolution}} & Unsupported & n/a \\
\end{longtable}
\endgroup

\paragraph{Reading the generated-workload results.}
\Cref{tab:counts} records targeted operation counts, identical across repetitions; \Cref{tab:synthetic-times} gives the four stage timings for every input pattern and entity count $T$. Counts describe the stated abstract operations, while times also include instrumentation and result validation. In particular, axiom-checking times end at rejection, and the separately timed operation still runs to exercise its intended workload.

\begin{table}[htbp]
\caption{Targeted operation counts for all generated input sizes, with one world.}\label{tab:counts}
\small
\begin{tabularx}{\textwidth}{@{}Yrrrrrr@{}}
\toprule Operation & $T=2$ & $T=3$ & $T=5$ & $T=9$ & $T=17$ & $T=33$ \\\midrule
Unary scan & $20$ & $30$ & $50$ & $90$ & $170$ & $330$ \\
Binary scan & $56$ & $123$ & $335$ & $1\,071$ & $3\,791$ & $14\,223$ \\
Closure rebuild & $252$ & $754$ & $3\,016$ & $15\,288$ & $92\,552$ & $631\,784$ \\
Family search & $98$ & $138$ & $218$ & $378$ & $698$ & $1\,338$ \\
Projection scan & $68$ & $150$ & $410$ & $1\,314$ & $4\,658$ & $17\,490$ \\
\bottomrule
\end{tabularx}
\end{table}

\begingroup
\fontsize{8}{10}\selectfont
\setlength{\tabcolsep}{2pt}
\begin{longtable}{@{}lrrrrr@{}}
\caption{All generated-input timings (mean $\pm$ SD), with one world, in milliseconds except model construction, in microseconds. The stages compile relation tables and reachability, assemble the finite model, run axiom checking until rejection, and separately execute the targeted operation. Targets are unary scans (Sparse), binary parthood scans (Dense), reachability recomputation (Cyclic), full product-family searches (Product), and tuple--slot projection reads and validation (Projection). Lean proof construction is excluded.}\label{tab:synthetic-times}\\
\toprule Family & $T$ & Compilation & Model construction & Axiom checking & Targeted operation \\\midrule
\endfirsthead
\multicolumn{6}{l}{\tablename~\thetable\ (continued)}\\
\toprule Family & $T$ & Compilation & Model construction & Axiom checking & Targeted operation \\\midrule
\endhead
\midrule\multicolumn{6}{r}{Continued on next page}\\
\endfoot
\bottomrule
\endlastfoot
Sparse & 2 & $0.00354 \pm 0.00048$ & $1.04 \pm 0.20$ & $0.307 \pm 0.056$ & $0.00140 \pm 0.00011$ \\
Sparse & 3 & $0.0117 \pm 0.0017$ & $0.82 \pm 0.20$ & $0.0168 \pm 0.0019$ & $0.000813 \pm 0.000084$ \\
Sparse & 5 & $0.0276 \pm 0.0024$ & $0.638 \pm 0.065$ & $0.0408 \pm 0.0030$ & $0.000738 \pm 0.000076$ \\
Sparse & 9 & $0.0987 \pm 0.0056$ & $0.538 \pm 0.057$ & $0.219 \pm 0.014$ & $0.000704 \pm 0.000057$ \\
Sparse & 17 & $0.561 \pm 0.037$ & $0.546 \pm 0.050$ & $1.995 \pm 0.079$ & $0.000821 \pm 0.000086$ \\
Sparse & 33 & $3.97 \pm 0.14$ & $1.02 \pm 0.50$ & $23.58 \pm 0.67$ & $0.00124 \pm 0.00035$ \\
Dense & 2 & $0.0068 \pm 0.0023$ & $0.78 \pm 0.36$ & $0.0125 \pm 0.0068$ & $0.0018 \pm 0.0012$ \\
Dense & 3 & $0.00985 \pm 0.00086$ & $0.542 \pm 0.073$ & $0.01290 \pm 0.00084$ & $0.000887 \pm 0.000076$ \\
Dense & 5 & $0.0257 \pm 0.0011$ & $0.517 \pm 0.053$ & $0.0397 \pm 0.0023$ & $0.001063 \pm 0.000060$ \\
Dense & 9 & $0.1069 \pm 0.0044$ & $0.475 \pm 0.056$ & $0.230 \pm 0.012$ & $0.001879 \pm 0.000087$ \\
Dense & 17 & $0.665 \pm 0.023$ & $2.0 \pm 1.1$ & $2.047 \pm 0.045$ & $0.00468 \pm 0.00023$ \\
Dense & 33 & $4.60 \pm 0.13$ & $1.7 \pm 1.1$ & $24.48 \pm 0.29$ & $0.0158 \pm 0.0013$ \\
Cyclic & 2 & $0.0086 \pm 0.0033$ & $1.08 \pm 0.43$ & $0.0171 \pm 0.0084$ & $0.00366 \pm 0.00044$ \\
Cyclic & 3 & $0.00939 \pm 0.00093$ & $0.621 \pm 0.077$ & $0.0144 \pm 0.0035$ & $0.00643 \pm 0.00028$ \\
Cyclic & 5 & $0.0244 \pm 0.0032$ & $0.533 \pm 0.085$ & $0.0392 \pm 0.0039$ & $0.0195 \pm 0.0011$ \\
Cyclic & 9 & $0.0974 \pm 0.0045$ & $0.546 \pm 0.041$ & $0.2235 \pm 0.0043$ & $0.0927 \pm 0.0046$ \\
Cyclic & 17 & $0.570 \pm 0.021$ & $0.679 \pm 0.065$ & $2.07 \pm 0.11$ & $0.554 \pm 0.019$ \\
Cyclic & 33 & $3.984 \pm 0.087$ & $1.56 \pm 0.34$ & $23.24 \pm 0.62$ & $3.85 \pm 0.17$ \\
Product & 2 & $0.0072 \pm 0.0024$ & $3.31 \pm 0.53$ & $0.055 \pm 0.055$ & $0.00313 \pm 0.00021$ \\
Product & 3 & $0.00919 \pm 0.00085$ & $2.06 \pm 0.12$ & $0.01339 \pm 0.00082$ & $0.001679 \pm 0.000065$ \\
Product & 5 & $0.0237 \pm 0.0013$ & $2.98 \pm 0.16$ & $0.045 \pm 0.017$ & $0.00192 \pm 0.00049$ \\
Product & 9 & $0.1008 \pm 0.0059$ & $7.0 \pm 1.0$ & $0.2272 \pm 0.0074$ & $0.00255 \pm 0.00018$ \\
Product & 17 & $0.596 \pm 0.022$ & $19.82 \pm 0.73$ & $2.017 \pm 0.065$ & $0.00398 \pm 0.00033$ \\
Product & 33 & $3.965 \pm 0.074$ & $71.4 \pm 5.0$ & $23.09 \pm 0.21$ & $0.0097 \pm 0.0045$ \\
Projection & 2 & $0.0072 \pm 0.0029$ & $1.03 \pm 0.37$ & $0.0132 \pm 0.0085$ & $0.0026 \pm 0.0029$ \\
Projection & 3 & $0.0093 \pm 0.0013$ & $0.629 \pm 0.063$ & $0.0128 \pm 0.0013$ & $0.000946 \pm 0.000088$ \\
Projection & 5 & $0.0244 \pm 0.0011$ & $0.646 \pm 0.072$ & $0.0388 \pm 0.0022$ & $0.001246 \pm 0.000050$ \\
Projection & 9 & $0.1035 \pm 0.0028$ & $0.621 \pm 0.042$ & $0.2212 \pm 0.0084$ & $0.00234 \pm 0.00015$ \\
Projection & 17 & $0.595 \pm 0.020$ & $0.67 \pm 0.13$ & $2.028 \pm 0.045$ & $0.00674 \pm 0.00039$ \\
Projection & 33 & $4.09 \pm 0.10$ & $1.28 \pm 0.45$ & $23.46 \pm 0.36$ & $0.0223 \pm 0.0028$ \\
\end{longtable}
\endgroup

\end{document}